\documentclass[aps,pra,reprint,groupedaddress,amsmath,amssymb]{revtex4-2}
\usepackage{graphicx}
\usepackage{mathtools,braket}
\usepackage{microtype}
\usepackage[hidelinks,bookmarksnumbered]{hyperref}
\hypersetup{pdftitle={Beyond reverse coherent information in thermal-loss channels},
            pdfauthor={Matthew Barber and Stefano Pirandola}}
\ifdefined\pdfglyphtounicode
  \InputIfFileExists{glyphtounicode-cmex.tex}{}{}
\fi
\DeclareMathOperator{\Tr}{Tr}

\newcommand{\arxivref}[1]{\href{https://arxiv.org/abs/#1}{arXiv:#1}}
\newcommand{\artref}[2]{\href{https://doi.org/#1}{#2}}
\newtheorem{theorem}{Theorem}

\begin{document}
\title{Beyond reverse coherent information in thermal-loss channels}
\author{Matthew Barber}
\author{Stefano Pirandola}
\affiliation{Department of Computer Science, University of York, York YO10 5GH, United Kingdom}

\begin{abstract}
For a pure-loss channel, the two-way quantum capacity equals the reverse
coherent information (RCI). We prove that every thermal attenuator with
positive noise below the entanglement-breaking threshold has a two-way
capacity strictly larger than its own RCI benchmark, both at every positive
photon budget and without an energy constraint. At finite energy, transferring a photon-number
register coherently lets the parties choose the hashing direction
in each sector. With time sharing, this protocol beats the optimal
time-shared RCI wherever that benchmark is positive. At prescribed
probe energy $N$, the signed yield of this two-copy protocol exceeds the
RCI by only order $N^{-2}$ as $N\to\infty$, even after discarding sectors
with negative yield. At every transmissivity, for sufficiently weak
noise, the supremum of our two photon-difference bounds over all finite
probe energies equals the limiting RCI.
To prove the unconstrained separation, we combine state merging, a
coherent vacuum flag, and a non-thermal input whose RCI deficit is smaller
than the gain from the flag. We also give a quantitative lower bound on
the excess rate in the joint limit of weak loss and low noise.
\end{abstract}
\maketitle

\section{Introduction}\label{sec:intro}

To communicate quantum information is to preserve the correlations
between a transmitted system and a reference that stays behind in the
sender's laboratory. A natural measure of how well a noisy channel does
this is the number of maximally entangled pairs that two distant
parties can establish per use~\cite{NielsenChuang,Simeone}. In an
optical link the carriers are bosonic modes, which may be described
either by their continuous quadratures or by their photon
numbers~\cite{Serafini,BvL,Weedbrook}. We need both descriptions here.
The Gaussian one gives the entropies of the shared state; the photon
numbers tell the parties in which direction their classical
communication will yield more entanglement.

For a fibre with pure loss, assisted by unlimited two-way classical
communication, the quantum capacity is known exactly, both with
unlimited input energy~\cite{PLOB2017} and under a constraint on the
mean photon number~\cite{PureLoss2026}. In either case it equals
the reverse coherent information (RCI)~\cite{GarciaPatron2009,Pirandola2009}.
Thermal noise opens a gap between the best upper and lower bounds, and
despite recent improvements~\cite{BarberPirandola2026,MeleLamiGiovannetti2025,NoisyBounds2026}
it has not been known whether the RCI remains exact anywhere between
zero noise and the entanglement-breaking threshold.
Reference~\cite{LowNoise2026} shows that, under certain low-noise
conditions, the RCI is the best rate obtainable by one-way distillation
in the reverse direction from the output of a two-mode squeezed vacuum.
Our protocols communicate in both directions, so there is no conflict
with the separation proved here; where that criterion applies, they
show that two-way distillation of the same state does strictly better.

We show that two-way protocols beat the RCI strictly throughout this
region. At finite energy the advantage comes from fluctuations in the
photon numbers on the two sides of the channel. The signed gain of our
two-copy protocol fades as the probe energy grows, faster than the RCI
approaches its limit. The optimal advantage, however, does not fade
(Sec.~\ref{sec:discussion}), and for some channels a probe of modest
energy already beats the limiting RCI. To separate the two for every channel, we use a second protocol,
whose gain exceeds what a non-thermal input gives up in RCI.

Section~\ref{sec:benchmark} introduces the channel and the benchmarks
against which our protocols are measured. Section~\ref{sec:finite}
treats finite energy; Sec.~\ref{sec:unbounded} gives the separation
without an energy constraint and examines the same input under pure
loss; and Sec.~\ref{sec:corner} bounds the gain in the joint limit of
weak loss and low noise. Section~\ref{sec:discussion} considers what
remains open. The proofs are in Appendices~\ref{app:A}--\ref{app:L}.

\section{Thermal attenuation and the RCI benchmark}\label{sec:benchmark}

Let $\mathcal L_{\eta,n}$ be the channel that combines the signal with
a thermal mode of mean photon number $n=\bar n$ on a beam splitter of
transmissivity $0<\eta<1$~\cite{hw,holevoClass,Weedbrook}. We write
$d=1-\eta$, $w=dn$ for the mean number of noise photons at the output,
$G=1/d$, $\varphi(x)=x\log_2 x$ and
$g(x)=\varphi(1+x)-\varphi(x)$, with $\varphi(0)=0$.

Alice and Bob start in a product state and may use local operations
and unlimited two-way classical communication (LOCC). Each finite
block uses normal local instruments, memories on separable Hilbert
spaces, finitely many rounds and a finite or countable set of
public transcripts. The number of rounds may grow with block length.
One shared ebit lets Alice teleport a qubit to Bob~\cite{teleport}.
Conversely, faithful transmission of half of a Bell pair distributes
one ebit~\cite{Bennett1996}. The two-way quantum capacity therefore
equals the optimal rate of entanglement distribution.
Write $Q_2(N)$ for this capacity when the mean number of transmitted
photons, averaged over all uses and branches, including failures,
is at most $N$ per use.
The retained arm is unconstrained. We use $Q_2$ for the capacity
without an input energy constraint.

For a bipartite state $\sigma_{AB}$ the reverse and forward coherent
informations are
\[
 \begin{aligned}
 I_R(\sigma)&=S(A)_\sigma-S(AB)_\sigma,\\
 I_C(\sigma)&=S(B)_\sigma-S(AB)_\sigma .
 \end{aligned}
\]
Here $S$ denotes von Neumann entropy in bits. The parties can
always obtain zero by idling. We retain the signs of $I_R$ and $I_C$
when accounting for the entanglement consumed and produced at
different steps of a protocol.

Below the entanglement-breaking threshold $w<\eta$~\cite{holevoEB},
sending one arm of a two-mode squeezed vacuum (TMSV) with mean photon
number $N$ per arm leaves the parties with a Gaussian state $\Omega_N$.
Its local states are thermal. Write $y=\eta N+w$, $H=1+N+y$, and let
\begin{equation}\label{eq:1}
 \begin{aligned}
 \vartheta&=\frac{2\eta N(1+N)}{H+\sqrt{H^2-4\eta N(1+N)}},\\
 S&=g(N-\vartheta)+g(y-\vartheta).
 \end{aligned}
\end{equation}
The two arguments of $g$ are the mean occupations of the
thermal modes that diagonalize $\Omega_N$ (Appendix~\ref{app:A}). Thus $S$ is its joint
entropy and its RCI is $R(N)=g(N)-S$. The energy-constrained
converse of Ref.~\cite[Eqs.~(11)--(13)]{NoisyBounds2026} gives the upper bound
\[
 F(N)=\varphi(\vartheta)+\varphi(H-\vartheta)
 -\varphi(N)-\varphi(y)-S .
\]
Consequently $\max\{0,R(N)\}\le Q_2(N)\le F(N)$.
As $N\to\infty$, $R(N)$ tends to $C=\log_2 G-g(n)$ and $F(N)$ to the
Pirandola--Laurenza--Ottaviani--Banchi (PLOB) bound~\cite{PLOB2017}, so that,
in qubits per channel use,
\begin{equation}\label{eq:2}
 \max\{0,C\}\le Q_2\le C+n\log_2(1/\eta).
\end{equation}

\subsection{Optimization and time sharing}

Thermal inputs are optimal for the RCI. No input whose mean photon
number is at most $N$ per use, even one correlated across uses, has
a larger RCI per use than $R(N)$ (Appendix~\ref{app:A}). Since a rate of zero is
always available, we compare our protocols with the best time-shared
clipped RCI, $T(N)=\max_{0<p\le1}p\,[R(N/p)]_+$, where
$[x]_+=\max\{x,0\}$. No mixture of reverse hashing yields of TMSV
outputs with idling does better. For $N>0$, the partial transpose of $\Omega_N$
has a negative eigenvalue whenever $\eta N(1+N)>Ny$, equivalently
$w<\eta$~\cite{simon}, so Gaussian distillability~\cite{Giedke2001}
gives $Q_2(N)>0$. Appendix~\ref{app:C} reaches the same conclusion by a
photon-number projection~\cite{duan} followed by recurrence and
hashing~\cite{recurrence,Bennett1996}, and Theorem~S10 of
Ref.~\cite{MeleLamiGiovannetti2025} extends it, at every positive photon
budget, to every single-mode Gaussian channel that is not entanglement
breaking. Since $Q_2=\lim_{N\to\infty}Q_2(N)$~\cite[Corollary~2]{PirandolaEtAl2026},
positivity settles the case $C\le0$. It also settles small positive $C$,
at each fixed budget $N>0$ and without an energy constraint. Thermal
attenuators with a common bath occupation compose by multiplying their
transmissivities, so Bob can degrade $\mathcal L_{\eta,n}$ to the channel
with the same $n$ and $C=0$. The two-way capacity of that channel at the
given budget is positive, and it exceeds $C$ once $C$ is small enough,
though how small depends on the budget. Our earlier work~\cite{BarberPirandola2026} improved the lower
bound in part of the remaining region.

\subsection{Coherent transfer before hashing}

Bob can transfer part of his output coherently to Alice by state
merging~\cite{mergeNature,Merging2007}. Before any further test, the
change in the signed reverse hashing yield~\cite{DevetakWinter2005}
exactly offsets the entanglement cost of merging.

At finite energy Bob transfers a register holding his total photon
number. The cancellation still holds after Alice reads the photon-number
difference [Eq.~\eqref{eq:B3}]. Knowing this difference lets the parties
choose the better hashing direction in each sector.

For the unconstrained result Bob transfers all but a qubit of his
output. Alice uses the transferred system to test which copies to keep
for hashing. We account for the change in yield caused by this test
separately.

\section{Two-way gain at finite energy}\label{sec:finite}

Write $X$ and $Y$ for the total photon numbers held by Alice
and Bob, respectively, across two copies of $\Omega_N$. Define
\[
 G_N=\tfrac12\,\mathbb E\!\left[\max\left\{0,\log_2\frac{Y+1}{X+1}\right\}\right].
\]
\begin{theorem}\label{thm:1}
For every $0<\eta<1$, $0<N<\infty$ and $0<w<\eta$,
\begin{equation}\label{eq:3}
 Q_2(N)\ge R(N)+G_N,\qquad
 G_N\ge\frac{1-(1+w)^{-2}}{2(1+N)^2}.
\end{equation}
In particular, $Q_2(N)>T(N)$.
\end{theorem}

If $T(N)>0$, let $p$ attain the maximum defining $T(N)$. Using
Eq.~\eqref{eq:3} at energy $N/p$ on a fraction $p$ of the uses and
idling on the rest yields at least $T(N)+pG_{N/p}$. If $T(N)=0$,
the strict inequality follows from positivity.

\begin{figure}[tb]
 \includegraphics[width=\columnwidth]{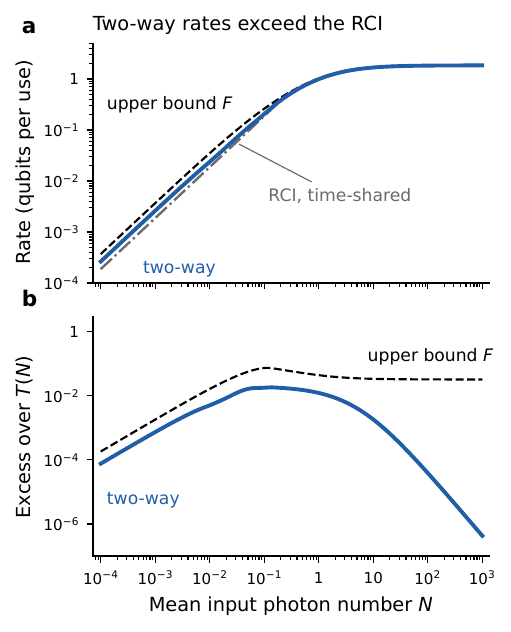}
 \caption{\label{fig:rates}Energy-constrained rates for $\eta=0.8$ and $\bar n=0.1$.
 (a) The upper bound $F$ (dashed), the time-shared clipped RCI $T$
 (dash-dotted), and an achievable two-way rate (solid) obtained from the upper
 concave envelope of the three sampled lower bounds and the origin.
 (b) Excess over $T$ of this rate (solid) and of $F$ (dashed).
 The latter tends to $n\log_2(1/\eta)$. The achievable rate exceeds $T$
 at all 361 positive sampled energies. Lines between samples guide
 the eye. Appendix~\ref{app:C} describes the calculation.}
\end{figure}

\subsection{Choosing the hashing direction}

The protocol acts on pairs of copies. Bob coherently attaches to his
modes a register holding his total photon number $Y$, and merges it
into Alice's laboratory at an entanglement cost of $H(Y|X)$. Alice
coherently subtracts her own total $X$ and announces $D=Y-X$. The input is invariant under
passive mixing of the two copies on Alice's side combined with the
conjugate mixing on the signal side [Eq.~\eqref{eq:B1}], and identical
thermal attenuators commute with such mixing, so the state is block
diagonal in $D$.
The mean RCI of the conditional states $\sigma_\delta$ exceeds that
of the pair by exactly $H(Y|X)$, so that paying for the transfer
leaves precisely the original RCI before the direction of hashing
is chosen. The advantage lies in that choice. By Schur's lemma, the
marginals of $\sigma_\delta$ are uniform within each photon-number
subspace of two modes, whose dimension is one more than its photon
number, so that
\begin{equation}\label{eq:4}
 I_C(\sigma_\delta)-I_R(\sigma_\delta)=
 \mathbb E\!\left[\log_2\frac{Y+1}{X+1}\,\middle|\,D=\delta\right],
\end{equation}
where $I_R$ and $I_C$ are the reverse and forward coherent
informations~\cite{GarciaPatron2009,schumacher}. The parties choose
forward hashing for $\delta>0$ and reverse hashing otherwise.
They may discard a sector if both rates are negative. Under pure
loss $Y\leq X$, so changing direction offers no gain. With thermal
noise, $X=0,Y\ge1$ alone gives the lower bound on $G_N$.
Appendix~\ref{app:B} proves Eq.~\eqref{eq:3} and derives the bound
$I_C(\Omega_N)+G'_N$ obtained by interchanging the parties, with
the ratio in $G_N$ inverted.

\subsection{Comparison with the benchmark}

Figure~\ref{fig:rates} compares three lower bounds. At the lowest
sampled energies the largest comes from bisecting blocks of modes
and correcting the Bell labels of the retained one-photon pairs
(Appendix~\ref{app:C}). At higher energies the photon-difference
bounds dominate, first with the parties interchanged and then as
in Theorem~\ref{thm:1}. Time sharing improves the sampled rates
in two intervals.

As the probe energy $N$ increases, $(1+N)^2G_N$ tends to a finite
positive limit. Discarding sectors with negative yield adds only
$\Gamma_N=O(N^{-2})$ to the signed rate [Eq.~\eqref{eq:B5}].
Since $C-R(N)$ is of order $1/N$, the sum $R(N)+G_N+\Gamma_N$
approaches $C$ from below.

A larger budget also permits lower-energy probes. At $\eta=0.97$
and $n=10$, the same probe with 30 photons on average achieves
$R(30)+G_{30}>C+2\times10^{-3}$ for every budget $N\geq30$.
At $\eta=1/2$ and $n=0.01$, however, both photon-difference rates
stay below $C$ at every finite probe energy. Even after discarding
negative-yield sectors and allowing time sharing, their supremum
is $C$ [Eq.~\eqref{eq:B6}], and the same holds at every transmissivity
once the noise is weak enough (Appendix~\ref{app:B}). A different
construction establishes the general separation.

The benchmark $T(N)$ concerns reverse hashing alone. At low energy
forward hashing can do better: for the channel of Fig.~\ref{fig:rates}
at $N=0.02$, $I_C(\Omega_N)\simeq0.0416$, whereas $T(N)\simeq0.0375$.
At some budgets, mixing the two directions across energies does better
again~\cite{NohPirandolaJiang2020},~\cite[Eq.~(S38)]{MeleLamiGiovannetti2025}.
At $N=0.1$, for instance, forward hashing at energy $0.05$ and reverse
hashing at $0.15$, used equally often, give about $0.1903$, against
$T(N)\simeq0.1874$. For $0<w<\eta$ and $N>0$, the two-way capacity
nevertheless exceeds every such mixture of the hashing yields. With
$b(x)=\max\{0,R(x),I_C(\Omega_x)\}$, Appendix~\ref{app:B} shows that
$Q_2(N)>\int b\,\mathrm d\mu$ for every law $\mu$ of probe energies with
mean at most $N$.

\section{Separation without an energy constraint}\label{sec:unbounded}

\begin{theorem}\label{thm:2}
For every $0<\eta<1$ and $0<n<\eta/d$,
\begin{equation}\label{eq:5}
 Q_2(\mathcal L_{\eta,n})>\max\{0,C\}.
\end{equation}
\end{theorem}

For $C\leq0$, Appendix~\ref{app:C} gives a positive rate at every
positive photon budget, as does Ref.~\cite[Theorem~S10]{MeleLamiGiovannetti2025}. For $C>0$ we construct a finite-energy
input and a protocol whose gain exceeds the gap between the
input's RCI and $C$. The strict inequality is fixed before taking
the coding limit.

\subsection{A signed rate from state merging}

For the proof we measure entropies in nats, writing $R_{\mathrm e}=C\ln2$.
Dividing a yield in nats by $\ln2$ converts it to ebits.
Alice prepares $\sum_a\sqrt{p_a}\ket a_A\ket a_S$, with $p$ of finite
mean, and sends $S$ to Bob. We purify the bath with a mode $F$, in
the state $\sum_j\sqrt{\tau_j}\ket{j,j}$, where $r=n/(1+n)$ and
$\tau_j=(1-r)r^j$, and call the unused output port together with $F$
the environment $E$. The input has RCI $R_{\mathrm e}(p)=S(A)-S(E)\le R_{\mathrm e}$.
Bob applies an isometry $B\to TQ$ and keeps $Q$. Transferring $T$
to Alice by state merging~\cite{Merging2007} costs $S(T|A)$, with a
negative cost indicating entanglement production. Before any test,
the signed yields of merging and reverse hashing~\cite{DevetakWinter2005}
satisfy
\begin{equation}\label{eq:6}
 \underbrace{S(A)-S(QE)}_{\text{merging}}+
 \underbrace{S(QE)-S(E)}_{\text{reverse hashing}}=R_{\mathrm e}(p).
\end{equation}
Alice may thus acquire almost the whole of Bob's output at no cost
relative to the RCI. By leaving Bob a single qubit, she gains the
freedom to choose which copies to hash. Related work treats entanglement of assistance~\cite{Smolin2005}
and uses state merging for helper-assisted distillation~\cite{DutilHayden2011}. Here Bob divides his own
output, merges most of it and leaves Alice free to test coherently
before hashing.

\subsection{A coherent vacuum flag}

Let $\sigma$ be the state of $QE$ after ideal merging and $\rho=\sigma_E$.
Alice's test has a single Kraus operator for survival (Appendix~\ref{app:D}).
If a click removes the subnormalized substate $X=\beta Z$, with
$0\le Z\le\sigma$ and $0<\beta<1$, the signed yield of the surviving
copies changes by $\Delta$, and with $W=\ln\sigma-I_Q\otimes\ln\rho$
and $f(y)=y+(1-y)\ln(1-y)$,
\begin{equation}\label{eq:7}
 \Tr XW-f(\beta)\Tr Z\le\Delta\le\Tr XW.
\end{equation}
We use $W$ as a quadratic form where both logarithmic expectations
are finite. Up to the logarithm base, its sign is opposite to that
of the expression in Ref.~\cite{Vempati2021}. Since $f(\beta)=O(\beta^2)$,
a positive $\Tr ZW$ guarantees a gain for small $\beta$.
To produce such a $Z$, Bob uses the isometry
\begin{equation}\label{eq:8}
 \ket0_B\mapsto\ket{m+1,1}_{TQ},\quad
 \ket b_B\mapsto\ket{b,0}_{TQ}\quad(b\ge1),
\end{equation}
which gives the vacuum and $m+1$ photons the same label in $T$.
The integer $m$ satisfies $(m+1)x\ge1-x$, with $x=r\eta$, and Bob
must not measure the flag. Alice builds her test from the amplitude
in which one bath photon enters and the unused port is in vacuum. The click state
is a coherent sum over bath occupations, so a click does not herald
that event. The shift of the vacuum ensures that the bath's purifying
partner $F$ contributes non-negatively to our lower estimate of the
expectation of $W$ (Appendix~\ref{app:E}), and with a sufficiently flat input
and the strength chosen below, the net change is positive.
If $p_a\le p_0$ for all $a$, this gives
\begin{equation}\label{eq:9}
 \frac{\Delta}{\beta t}\ge(1-\beta)
 \bigl[\alpha^2+H_m(p_m/p_0)^2\bigr]-\alpha,
\end{equation}
where $t=p_0\tau_1/d$, $\alpha=d^2\sum_a(a+1)\eta^a p_a/p_0\le1$
and $H_m>0$ depends only on the channel and $m$ (Appendix~\ref{app:E}).

\subsection{Choosing a source with a small RCI deficit}

To beat the channel benchmark we need $\Delta>R_{\mathrm e}-R_{\mathrm e}(p)$.
For a TMSV, the signed gain of this flag at strength
$\beta=H_m/[2(1+H_m)]$ and the RCI deficit both scale as $p_0$
at high energy. At every finite energy this signed gain is smaller
than the deficit (Appendix~\ref{app:F}). We therefore choose
an input whose deficit is $o(p_0)$, so that any fixed positive
coefficient in Eq.~\eqref{eq:9} will do. Set
\begin{equation}\label{eq:10}
 u_a=\ln\!\left(1+\frac{L}{a+1}\right),\quad
 p_a=u_a^4\bigg/\sum_{b\ge0}u_b^4.
\end{equation}
This input has finite mean energy for every $L>0$. Both $p_a/p_0$
and $\alpha$ tend to one as $L\to\infty$ for fixed $a$, and the
deficit is smaller by a logarithm,
\begin{equation}\label{eq:11}
 0\le R_{\mathrm e}-R_{\mathrm e}(p)=O_{\eta,n}\bigl(p_0/\ln(1+L)\bigr).
\end{equation}
With $m$ and $\beta=H_m/[2(1+H_m)]$ fixed first, the right side of
Eq.~\eqref{eq:9} tends to $H_m/2>0$, so at some large but finite $L$
the gain exceeds the deficit. Finite cutoffs and the coding theorems
then complete the proof of Theorem~\ref{thm:2} (Appendices~\ref{app:D}--\ref{app:G}).

\subsection{The same source under pure loss}

Under pure loss the untruncated source in Eq.~\eqref{eq:10} has
a strictly positive RCI deficit at every finite $L$. Even arbitrary
two-way distillation on its output cannot recover that deficit
(Appendix~\ref{app:H}).

\begin{theorem}\label{thm:3}
At $n=0$ and for every $L>0$, the two-way distillable
entanglement of the state produced from the input~\eqref{eq:10}
is $R_{\mathrm e}(p)/\ln2$.
\end{theorem}

The proof rests on the identity
$u_a=\int_0^1 y^a(1-y^L)/(-\ln y)\,\mathrm dy$, which makes the
reduced signal a mixture of thermal states, and hence of coherent
states. Under pure loss each coherent state gives a product state
on Bob's output and the environment. Their separable mixture implies
$W\leq0$ for the test in Eq.~\eqref{eq:7}. Appendix~\ref{app:H} extends
the finite-dimensional distillation identity for a separable
complement to this untruncated source.

\section{Gain at small loss and low noise}\label{sec:corner}

As the bath occupation decreases, the condition $(m+2)r\eta\ge1$
forces the shift in Eq.~\eqref{eq:8} to grow. To quantify the gain in
this regime, we use a uniform distribution over the first $L$ photon
numbers and a coherent superposition of two adjacent photon shifts.
The ideal test cancels the vacuum amplitude and retains two
one-photon amplitudes. The finite projection leaves a residual
that vanishes as $L$ increases at fixed channel parameters.

The lower bound per site carries a factor $1/L$. For sufficiently
small loss it is positive at the strength chosen in
Appendix~\ref{app:J} and sufficiently large $L$. We use a triangular
lattice with a number of sites proportional to $L$. Bob transfers
the site label coherently, so Alice can implement all tests as
outcomes of one measurement. Let
\[
 \kappa=\frac45\int_0^\infty e^{-x}\frac{1-x}{1+x}\,\mathrm dx>0.
\]

\begin{theorem}\label{thm:4}
As $d$ and $n$ tend to zero, at any relative rates,
\begin{equation}\label{eq:12}
 \liminf_{d,n\downarrow0}
 \frac{(Q_2-C)\ln(1/d)}{nd^2}
 \ge\frac{25\pi\kappa^2}{32\sqrt3\,\ln2}\simeq 0.0486.
\end{equation}
\end{theorem}

The proof in Appendices~\ref{app:I} and~\ref{app:J} is analytic.
For $\eta=0.99$ and $n=10^{-4}$, the square-lattice construction
of Appendix~\ref{app:K} gives a gain of at least
$3\times10^{-12}/\ln 2$ bits per use.


\section{Discussion}\label{sec:discussion}

Thermal noise, however weak, changes the standing of the RCI in
two-way quantum communication. For pure loss the RCI is the two-way
capacity. For any noise below the entanglement-breaking threshold,
$0<w<\eta$, it falls strictly short, both at every positive photon
budget and without an energy constraint.

At finite energy the advantage comes from fluctuations in the photon
numbers held by Alice and Bob. Photons entering from the thermal bath
can make forward hashing the better choice, and the parties gain by
letting the direction of their classical communication follow the
photon numbers. The gain that our two-copy protocol draws from these
fluctuations vanishes as the energy grows, although the optimal
advantage does not.
Without an energy constraint the mechanism is different: a non-thermal
input, together with a coherent test that uses the correlations created
by the bath.

The separation also bears on the distillation of Gaussian states. By
Corollary~5, Eq.~(20), of Ref.~\cite{PirandolaEtAl2026},
$Q_2(N)=E_D(\Omega_N)$, where $E_D$ denotes two-way distillable
entanglement. Combining Theorem~\ref{thm:2} with $Q_2(N)\to Q_2$ and
$R(N)\to C$ gives
\[
 \lim_{N\to\infty}\bigl[E_D(\Omega_N)-R(N)\bigr]=Q_2-C>0.
\]
The advantage of optimal two-way distillation therefore persists at
arbitrarily large squeezing, even though the gain of our two-copy
photon-number protocol vanishes there.

The two-way capacity itself remains unknown. Completely
PPT-preserving operations~\cite{rains} attain the PLOB
bound~\cite{PPT2026}, which raises the question of how closely LOCC
can approach it. At weak loss and low thermal noise our guaranteed
improvement is of order $nd^2/\ln(1/d)$, against an available gap of
order $nd$. Appendix~\ref{app:L} shows that the signed hashing gain of
our lattice test, at strength $\beta=bd$ and with Bob's photon cutoff
removed before the signal dimension grows, is at most of order
$nd/\ln(1/d)$, a vanishing fraction of that gap.

Several questions therefore remain. We do not know whether collective
processing of larger blocks of modes gives stronger improvements, nor
whether interactive LOCC protocols can gain an amount of order
$\bar n(1-\eta)$, and so recover a non-zero fraction of the gap to the
PLOB bound. Above all, we do not know whether LOCC can attain that
bound at all, or whether thermal noise separates LOCC from completely
PPT-preserving operations.


\medskip
\noindent \textbf{Acknowledgements.~}This work was supported by UK Research and Innovation (UKRI) through the Integrated Quantum Networks Research Hub (IQN, EP/Z533208/1). In preparing this work we used two large language models. OpenAI's ChatGPT (GPT-6 Astra) proposed candidate derivations and proofs, helped to develop them and improved the presentation. Anthropic's Claude (Opus 5.5) checked derivations numerically, verified the references and assisted in preparing the manuscript. Claude computed and plotted the rates in Fig.~\ref{fig:rates}, and code written with ChatGPT recomputed them independently. Both were directed by prompts that the authors wrote, and every result, derivation and proof obtained with their help was independently examined, verified and, where necessary, revised by the authors, who take full responsibility for the content of this work.

\onecolumngrid

\appendix

\section{The reverse coherent information at finite energy}\label{app:A}

We first optimize the signed RCI over inputs of fixed block length, allowing
arbitrary correlations between uses, and then the rate obtainable when a
protocol may leave some uses idle. In Appendices~\ref{app:A}--\ref{app:C} entropies
are in bits unless otherwise stated.

\subsection{The two-mode output and its entropy}

We use quadratures satisfying $[\hat q,\hat p]=i$, so the vacuum covariance
matrix is $I_2/2$. The two-mode squeezed vacuum shared between Alice's
reference $A$ and the signal $S$ is
\[
 \ket{\psi_N}_{AS}=\frac{1}{\sqrt{1+N}}\sum_{a\ge0}
 \left(\frac{N}{1+N}\right)^{a/2}\ket a_A\ket a_S .
\]
Each arm has a geometric photon-number distribution of mean $N$. The beam
splitter multiplies the input cross correlations by $\sqrt{\eta}$ and
changes the mean of the transmitted arm to $y=\eta N+w$. In the ordering
$(q_A,p_A,q_B,p_B)$ the covariance matrix of $\Omega_N$ is
\[
 V_{AB}=\begin{pmatrix}
 (N+\tfrac12) I_2 & c Z\\
 c Z & (y+\tfrac12) I_2
 \end{pmatrix},
 \qquad Z=\operatorname{diag}(1,-1),\qquad c=\sqrt{\eta N(1+N)}.
\]
A two-mode squeezing transformation diagonalizes this matrix~\cite{Serafini,Weedbrook}.
In fact the off-diagonal block of the transformed matrix vanishes for an
inverse squeezing of parameter $s$ with $\tanh(2s)=2c/H$ and $H=1+N+y$.
The difference of the two local variances stays $N-y$, while their sum
becomes $\Upsilon=\sqrt{H^2-4c^2}$. Subtracting the vacuum variance from
each diagonal block gives the two mean thermal occupations
\[
 \frac{\Upsilon-1+N-y}{2}=N-\vartheta,\qquad
 \frac{\Upsilon-1-N+y}{2}=y-\vartheta,\qquad
 \vartheta=\frac{H-\Upsilon}{2}=\frac{2c^2}{H+\Upsilon}.
\]
The transformation is unitary, so adding the entropies of the two
thermal modes gives Eq.~\eqref{eq:1}. Since Alice's marginal has entropy
$g(N)$, this also gives $R(N)$. The following argument shows why
correlations among several input modes cannot raise this benchmark.

\subsection{Optimality of the product thermal input}

Let $\Phi$ be the Gaussian complementary channel of $\mathcal L_{\eta,n}$, formed by the
unused beam-splitter output and the purifier of the bath, and let $\theta_N$ be the thermal
state of mean photon number $N$. For an $m$-mode input $\xi$ whose total mean photon number
is at most $mN$, put
\[
  \mathcal F_m(\xi)=S(\xi)-S(\Phi^{\otimes m}(\xi)),
\]
which is the RCI~\cite{GarciaPatron2009} obtained by sending $\xi$ while Alice
holds its purification. The Stinespring isometry~\cite{stine} leaves a pure
state on Alice's reference, Bob's outputs $B^m$, and the full environment $E^m$,
so that $S(A)=S(\xi)=S(B^mE^m)$ and $S(AB^m)=S(E^m)$. In particular,
\[
 \mathcal F_m(\xi)=S(B^m|E^m).
\]
This representation is useful because strong subadditivity~\cite{ssa} implies
concavity of conditional entropy in the joint state. The latter depends linearly
on $\xi$, so $\mathcal F_m$ is concave. All these entropies are finite at finite
mean energy.

For $N=0$ the only input is the joint vacuum. Assume $N>0$. Displacements of the input, local phase rotations and
permutations of the modes all leave $\mathcal F_m$ unchanged, by covariance and the unitary
invariance of entropy. If the budget is not saturated, choose a displacement that raises the
mean energy to $mN$. Averaging each mode independently over the phases $0,2\pi/3,4\pi/3$
and then averaging over all permutations gives a state $\bar\xi$ with
$\mathcal F_m(\bar\xi)\geq\mathcal F_m(\xi)$. Independent phase averaging sets
$\langle a_i\rangle$, $\langle a_i a_j\rangle$ and the off-diagonal
$\langle a_i^\dagger a_j\rangle$ to zero for the input annihilation operators
$a_i$. Permutation averaging makes each $\langle a_i^\dagger a_i\rangle=N$.
Consequently $\bar\xi$ has the first and second moments of
$\Theta=\theta_N^{\otimes m}$, even though correlations may remain in higher moments.

We now use Gaussian extremality (see also Ref.~\cite{wolf}). The Gaussian channel
$\Psi=\Phi^{\otimes m}$ preserves this agreement of moments. The logarithms of the Gaussian
states $\Theta$ and $\Psi(\Theta)$ are quadratic up to constants, and, for $w>0$, both
states have full support, since $N>0$ and the complementary thermal occupations
$N-\vartheta$ and $y-\vartheta$ of Eq.~\eqref{eq:1} are positive (at $w=0$ the purifier is
in vacuum, and one works on the occupied support instead). Indeed, with
$\Upsilon^2=H^2-4\eta N(1+N)$, one has $\Upsilon^2-(1+N-y)^2=4(1+N)w$ and
$\Upsilon^2-(1-N+y)^2=4N(1-\eta+w)$.

For a Gaussian reference $\chi$ and a state $\zeta$ supported on
$\operatorname{supp}\chi$ with the same first and second moments, the quadratic form of $\log_2\chi$ gives
$\Tr(\zeta\log_2\chi)=\Tr(\chi\log_2\chi)$. Hence
$D(\zeta\Vert\chi)=S(\chi)-S(\zeta)$. Applying this identity at the input and
at the output of $\Psi$, and using data processing of relative entropy~\cite{lind},
gives
\begin{equation}\label{eq:A1}
 mR(N)-\mathcal F_m(\bar\xi)=D(\bar\xi\Vert\Theta)-D(\Psi(\bar\xi)\Vert\Psi(\Theta))\geq 0.
\end{equation}
Since $\mathcal F_m(\xi)\leq\mathcal F_m(\bar\xi)$, the product thermal state
achieves the maximum $mR(N)$ for every block length. Enlarging the budget enlarges
the admissible input set, so $R$ is non-decreasing. To prove concavity, mix the
thermal optimizers at two energies, apply concavity of $\mathcal F_1$ to the
mixture, and bound its value by thermal optimality at the mean energy.

\subsection{Time sharing after clipping}

For $w>0$ the vacuum gives $R(0)=-g(w)<0$, whereas idling gives zero. To account
for this option, take the active blocks of positive signed rate to occupy fractions
$\lambda_i$ of all uses and have mean energies $N_i$ per use. Set
$p=\sum_i\lambda_i>0$. Monotonicity and concavity give
\[
 \sum_i\lambda_iR(N_i)
 \leq p R\left(\frac{\sum_i\lambda_iN_i}{p}\right)\leq pR(N/p).
\]
Spending $N/p$ photons per active use and sending vacuum on the rest attains
this bound whenever it is positive. A uniformly random permutation of the uses
ensures the same unconditional budget at every position. The best time-shared clipped RCI is therefore
\[
 T(N)=\max_{0\leq p\leq 1}p\,[R(N/p)]_+,\qquad T(0)=0,
\]
where the value at $p=0$ is defined by continuity to be zero since $0\le p[R(N/p)]_+\le p\,g(N/p)\to 0$.
Equivalently, $T(N)=N\max_{x\ge N}[R(x)]_+/x$ for $N>0$. This ratio gives the
slope of the line joining the origin to the clipped RCI curve at energy $x$.

For $0<w<\eta$ and $N>0$, suppose first that $T(N)>0$ and choose a
maximizing $p$. Applying Eq.~\eqref{eq:3} at energy $N/p$ and idling
on the remaining uses certifies $T(N)+pG_{N/p}>T(N)$. If $T(N)=0$, the
positivity of $Q_2(N)$~\cite{Giedke2001} suffices. The optimization over $p$ matters because $R(N)+G_N$ itself
can lie below $T(N)$ at the same energy.

\section{Coherent photon-number transfer and proof of Theorem~\ref{thm:1}}\label{app:B}

In this appendix $\log$ is to base two and $\ln$ is natural. Let $A=A_1 A_2$ and $B=B_1
B_2$ be the two local pairs in $\rho=\Omega_N^{\otimes 2}$, with total photon numbers $X$
and $Y$ and spectral projectors $P_x$ and $Q_y$. We also write $X,Y$ for the classical
variables with joint law $\Tr[(P_x\otimes Q_y)\rho]$. For a bipartite state $\sigma$ put
$I_R(\sigma)=S(\sigma_A)-S(\sigma)$ and $I_C(\sigma)=S(\sigma_B)-S(\sigma)$, both of which
are signed.

The aim is to learn the sign of $Y-X$ while preserving the coherences that
contribute to the RCI. Measuring $X$ and $Y$ separately would also distinguish
$(x,y)$ from $(x+1,y+1)$, even though both have the same difference. We instead
use a coherent register to implement a measurement of the difference alone.

\subsection{Cutoff and photon-number symmetry}

Each party first tests whether its local total is at most
$K$, and the parties keep the joint successes, which occur with probability $s_K$ and leave
the normalized state $\sigma=\sigma_K$. The success operation is the cutoff
projection itself, so the successful branch retains coherences among all
allowed totals.
To see its symmetry, write the two input TMSVs, with $S$ denoting the two
signal modes, as
\[
 \frac{1}{1+N}\sum_{x\ge0}\left(\frac{N}{1+N}\right)^{x/2}
 \sum_{i=0}^x\ket{i,x-i}_A\ket{i,x-i}_S .
\]
At fixed $x$ the inner sum is an unnormalized maximally entangled vector.
It is invariant under $\Gamma(U)\otimes\Gamma(\bar U)$ for $U\in U(2)$,
where $\Gamma(U)$ is the passive mixing of two modes. The two identical thermal
channels commute with passive mixing because the bath modes have the same
temperature. The local cutoff projectors also commute with these transformations.
Consequently,
\begin{equation}\label{eq:B1}
 [\sigma,\Gamma(U)_A\otimes\Gamma(\bar U)_B]=0\quad(U\in U(2)),\qquad [\sigma,Y-X]=0,
\end{equation}
the second relation following on taking $U=e^{i\phi}I_2$. For $D=Y-X$ let
$\Pi_\delta=\sum_{y-x=\delta}P_x\otimes Q_y$, and write $p_\delta=\Tr(\Pi_\delta\sigma)$
and $\sigma_\delta=\Pi_\delta\sigma\Pi_\delta/p_\delta$. Then
\begin{equation}\label{eq:B2}
 \sigma=\bigoplus_\delta p_\delta\sigma_\delta,\qquad
 S(\sigma)=H(D)+\sum_\delta p_\delta S(\sigma_\delta).
\end{equation}

The direct sum is over the differences with $p_\delta>0$. It allows coherences
between different values of $x$ inside each $\delta$ block.

\subsection{Coherent transfer and its entanglement cost}

Bob applies the isometry $V=\sum_{y\leq K}Q_y\otimes\ket{y}_{\mathsf C}$,
which adds a register $\mathsf C$ of dimension $2K+1$ and leaves his modes in place, and merges $\mathsf C$
into Alice's laboratory, with $A$ as side information and with $B$ and a purification of
$\sigma$ as the reference~\cite{Merging2007}. Alice then subtracts $X$ from $\mathsf C$ coherently,
modulo $2K+1$, each difference having a distinct representative in $[-K,K]$. After ideal
transfer the state is exactly
\[
 \omega_{AB\mathsf C}=\sum_\delta p_\delta\,\sigma_\delta\otimes\ket{\delta}\!\bra{\delta}_{\mathsf C},
\]
since the composite isometry attaches $\ket{y-x}$ to each $(x,y)$ subspace and
Eq.~\eqref{eq:B2} excludes terms between distinct differences. Alice may therefore read $\mathsf C$
and announce $\delta$ without disturbing $\sigma_\delta$. The subtraction is unitary on
$A\mathsf C$, and Bob's isometry preserves Alice's marginal, so the cost of merging is
\[
 c=S(A\mathsf C)_\omega-S(\sigma_A)=H(D)+\sum_\delta p_\delta S((\sigma_\delta)_A)-S(\sigma_A),
\]
and inserting Eq.~\eqref{eq:B2} gives
\begin{equation}\label{eq:B3}
 \sum_\delta p_\delta I_R(\sigma_\delta)-c=I_R(\sigma).
\end{equation}
Thus any increase in mean signed RCI from resolving the blocks is exactly
offset by the merging cost.

We can evaluate $c$ directly before the subtraction. Tracing out $B$ removes
cross terms between distinct $y$ values. At fixed $y$ the marginal on $A$ is
invariant under $\Gamma(U)$, by Eq.~\eqref{eq:B1}. The $x$-photon subspace
carries the irreducible representation $\operatorname{Sym}^x(\mathbb C^2)$
of dimension $x+1$, and different $x$ give inequivalent representations.
Schur's lemma therefore gives the reduced state just before subtraction as
\[
 \sum_{x,y} p_{xy}\frac{P_x}{x+1}\otimes\ket y\!\bra y_{\mathsf C},
 \qquad p_{xy}=\Tr[(P_x\otimes Q_y)\sigma].
\]
Its entropy is $H(X,Y)+\mathbb E_\sigma\log(X+1)$, while
$S(\sigma_A)=H(X)+\mathbb E_\sigma\log(X+1)$. Hence $c=H(Y|X)\ge0$,
with all classical entropies evaluated on the retained pairs.

\subsection{Choosing the direction of hashing}

By Eq.~\eqref{eq:B1}, each conditional marginal
commutes with every local passive transformation. Applying the same argument to both parties gives, with
$q_{x|\delta}=\Pr_\sigma(X=x\mid D=\delta)$ and both sums restricted to the $x$ with $q_{x|\delta}>0$,
\[
 (\sigma_\delta)_A=\sum_x q_{x|\delta}\frac{P_x}{x+1},\qquad
 (\sigma_\delta)_B=\sum_x q_{x|\delta}\frac{Q_{x+\delta}}{x+\delta+1}.
\]
The two direct sums have the same weights, so the Shannon terms cancel in
$S((\sigma_\delta)_B)-S((\sigma_\delta)_A)=I_C(\sigma_\delta)-I_R(\sigma_\delta)$.
The remaining terms are the mean difference of the logarithms of the sector
dimensions, giving Eq.~\eqref{eq:4} for the retained state. In particular,
$\log[(Y+1)/(X+1)]$ has the same sign throughout each block. This permits
taking the positive part inside the conditional expectation without knowing $X$.

For example, in the block $D=1$ the two sector dimensions are $x+1$
and $x+2$. The entropy difference is the average of
$\log_2[(x+2)/(x+1)]$, which is positive for every allowed $x$.
Alice can therefore select forward hashing after learning only $D=1$.
Coherence between the $(0,1)$ and $(1,2)$ sectors, for instance, is
preserved. Resolving the two totals separately would destroy it.

On many retained pairs the parties group the states by the announced $\delta$,
hash forward when $\delta>0$ and in reverse otherwise~\cite{DevetakWinter2005},
and discard any group whose chosen rate is negative.
The hashing inequality, the law of large numbers for the finitely many labels and
Eq.~\eqref{eq:B3} together give a net yield per retained pair of at least
\[
 \sum_\delta p_\delta\max\{0,I_R(\sigma_\delta),I_C(\sigma_\delta)\}-c
 \geq I_R(\sigma)+\mathbb E_\sigma\left[\max\left\{0,\log\frac{Y+1}{X+1}\right\}\right],
\]
and contractivity of the trace distance keeps the vanishing error of merging negligible throughout.

\subsection{Supplying the initial entanglement and removing the cutoff}

Fix $K$ and a positive net yield. Let $a$ slightly exceed the merging
cost $c$ and let $b>a$ be an achievable gross yield per retained pair.
Appendix~\ref{app:C} gives a distillation rate $r_0>0$ from copies of
$\Omega_N$ at the same energy. Distil the $ma$ ebits needed for the
first batch of $m$ retained pairs and reserve $ma$ of the $mb$ output
ebits for each subsequent batch. With $\mathsf K$ batches the rate per use
is at least
\[
 \frac{\mathsf K m(b-a)}{ma/r_0+2\mathsf K m/(s_K-\epsilon)}
 \ \longrightarrow\ \frac{s_K}{2}(b-a)
\]
as $\mathsf K\to\infty$ and $\epsilon\downarrow0$. First take $m\to\infty$
at fixed $\mathsf K,K$ and $0<\epsilon<s_K$. The probability of too few
successes and the sum of the seed and batch errors then tend to zero.
The initial entanglement therefore costs a vanishing fraction of the uses.

If the signed lower bound is non-positive, the parties can simply idle.
It remains to take $K\to\infty$. Then $s_K\to1$ and $\sigma_K\to\rho$ in trace
norm. Since the projectors commute with total energy,
$\mathbb E_{\sigma_K}(X+Y)\le 2(N+y)/s_K$ is uniformly bounded for large $K$.
Thus $I_R(\sigma_K)\to 2R(N)$ by the continuity
of entropy under an energy constraint~\cite{Winter2016}. For the non-negative gain,
multiplication by $s_K$ merely restricts the expectation to $X,Y\leq K$, and monotone
convergence and division by two give the first inequality in Eq.~\eqref{eq:3}. For the
bound on $G_N$, note that the logarithm is at least one on the event $X=0$, $Y\geq 1$.
Alice's arms are thermal, so $\Pr(X=0)=(1+N)^{-2}$. Given this event the two inputs are in
vacuum and the two outputs are independent thermal modes of mean $w$, and the event
therefore has probability $(1+N)^{-2}[1-(1+w)^{-2}]$. Teleportation with the distilled
ebits completes the proof.

\subsection{Interchanging Alice and Bob}

Interchanging the parties in the transfer step gives $E_D(\Omega_N)\geq
I_C(\Omega_N)+G'_N$, where $G'_N=\tfrac12\mathbb E[\max\{0,\log_2((X+1)/(Y+1))\}]$, so that
$E_D(\Omega_N)$ exceeds both single-copy hashing rates. Indeed $X=0,Y>0$
gives $G_N>0$, and $X>0,Y=0$ has positive probability because photons can
be lost and the bath has a vacuum component. This gives $G'_N>0$.

The crossing of the two rates can be determined using only marginal statistics. Since $\mathbb
E[\max\{0,-U\}]=\mathbb E[\max\{0,U\}]-\mathbb E U$ for $U=\log_2[(Y+1)/(X+1)]$, the
quantity $G'_N$ follows from $G_N$ and the two marginal laws, which are negative binomial
of order two with respective means $N$ and $y$ per mode for $X$ and $Y$. Indeed, since $2g(N)=H(X)+\mathbb
E\log_2(X+1)$ and likewise for $y$ and $Y$, the two bounds differ by
\[
 I_C(\Omega_N)+G'_N-R(N)-G_N=[H(Y)-H(X)]/2.
\]
For a per-mode mean $u$ the total has probability-generating function
$P_u(z)=(1+u-uz)^{-2}$. For $v>u$ the ratio
\[
 \frac{P_v(z)}{P_u(z)}=\left[\frac uv+\frac{1-u/v}{1+v-vz}\right]^2
\]
is itself a probability-generating function, so the distribution for the
larger mean is a convolution of that for the smaller mean with independent,
non-constant noise $Z'$. Let $Z$ have generating function $P_u$, independently of $Z'$.
Then $H(Z+Z')\geq H(Z+Z'|Z')=H(Z)$, with equality only if $Z+Z'$ is independent
of $Z'$. This is impossible because distinct translates of the law of $Z$ differ. The difference therefore has the sign of $y-N=d(n-N)$,
and the two bounds cross exactly at $N=n$. Under pure loss $Y\leq X$ almost surely, and the
gain of Theorem~\ref{thm:1} vanishes, in agreement with Refs.~\cite{PureLoss2026}. Because Alice's
announcement and the choice of direction use communication both ways, these results are
consistent with Ref.~\cite[Corollary~3]{LowNoise2026}, which shows that under certain low-noise
conditions the one-way distillable entanglement of $\Omega_N$ in the reverse direction is
exactly $R(N)$. Where those conditions hold, $E_D(\Omega_N)$ strictly exceeds it.

\subsection{Beating every mixture of the two hashing directions}

Fix $0<w<\eta<1$ and $N>0$, and let $b(x)=\max\{0,R(x),I_C(\Omega_x)\}$
for $x>0$, with $b(0)=0$. If the probe energies are distributed according
to a law $\mu$ of mean at most $N$, mixing the hashing yields
$I_C(\Omega_x)$, $R(x)$ and $0$ gives at most $\int b\,\mathrm d\mu$. The
comparison concerns these yields, not arbitrary one-way distillation. The
two transfer bounds and positivity give $Q_2(x)>b(x)$ at every $x>0$. The
function $b$ is continuous and bounded, since $R(x)$ and $I_C(\Omega_x)$
have finite limits as $x\to\infty$. The laws with mean at most $N$ form a
weakly compact set, by tightness and lower semicontinuity of the mean, so
$\int b\,\mathrm d\mu$ attains its supremum $\beta_N$ at some law $\mu_*$.
If $\beta_N>0$, $\mu_*$ gives positive weight to $x>0$, where
$Q_2(x)>b(x)$. Time sharing makes $Q_2$ concave in the budget, and it is
non-decreasing, so Jensen's inequality gives
$Q_2(N)\geq\int Q_2\,\mathrm d\mu_*>\int b\,\mathrm d\mu_*=\beta_N$. If
$\beta_N=0$, positivity of $Q_2(N)$ suffices. Thus $Q_2(N)>\beta_N$.

\subsection{Large-energy behaviour of the photon-difference gain}

Fix $0<w<\eta<1$. To compare the gain with $C-R(N)$, write $\Xi(z)=1+w-wz$ and
$q(z)=[1-\eta+w+(\eta-w)z]/[z\Xi(z)]$. Summing the two stages of Appendix~\ref{app:C} gives
\[
 \mathbb E[z^{Y-X}\mid X=x]=\Xi(z)^{-2}q(z)^x,\qquad
 \Pr(X=x)=\frac{x+1}{(1+N)^2}\left(\frac{N}{1+N}\right)^x.
\]
At fixed $x$ the conditional law is independent of $N$. Since
$q(1)=1$ and $q'(1)=-d<0$, choose $1<z<1+1/w$ with $q(z)<1$.
Markov's inequality gives the exponential upper bound
\[
 \Pr(Y>X\mid X=x)\leq \frac{q(z)^x}{z\Xi(z)^2}.
\]
For $k=Y-X>0$ one has
$\log_2(1+k/(x+1))\leq k/[(x+1)\ln 2]$ and $k\leq z^k/(z-1)$, so the summand of
$(1+N)^2G_N$ at $X=x$ is at most $\Xi(z)^{-2}q(z)^x/[2(z-1)\ln 2]$, uniformly in $N$.
Dominated convergence and the vacuum event then show that $(1+N)^2G_N$ tends to a finite,
strictly positive limit.

For the deficit, Eq.~\eqref{eq:F5} gives directly
\[
 \lim_{N\to\infty} N[C-R(N)]\ln2
 =\frac{\eta}{d}\int_0^1\frac{u(1-u)}{n+1-u}\,\mathrm du
 =\frac{\eta}{d}\left[n+\tfrac12-n(n+1)\ln(1+1/n)\right]>0 .
\]
Indeed, the integrand in Eq.~\eqref{eq:F5} multiplied by $N$ is
bounded by $\eta u/d$, so dominated convergence applies.
The deficit therefore dominates $G_N$ at sufficiently large $N$.

\subsection{Two examples of optimization over probe energy}

For $\eta=0.97$ and $n=10$, a probe of energy $N=30$ already beats
$C$. Given $X=x$, the generating function above shows that $Y$ has the law of
$x-\tilde J+\tilde K$, where $\tilde J\sim\operatorname{Bin}(x,0.33)$ and $\tilde K$
independently counts the failures before $x+2$ successes of probability $10/13$.
These auxiliary variables reproduce the conditional law of $Y$, not the physical
numbers of lost and added photons. Only $\tilde K>\tilde J$
contributes to the gain. Restricting the sum to $x,k\leq 100$ and
using $\ln(1+u)\geq 2u/(2+u)$ gives the rational lower bound
\[
 G_{30}\ln 2\geq\sum_{x=0}^{100}\frac{x+1}{31^2}
 \left(\frac{30}{31}\right)^x\sum_{j=0}^{\min(x,99)}
 \sum_{k=j+1}^{100}\Pr(\tilde J=j,\tilde K=k\mid X=x)
 \frac{k-j}{2(x+1)+k-j}>\frac{19}{1000}.
\]
To bound the deficit, use the integral identity in Eq.~\eqref{eq:F5}
with $\ln(1+u)\leq u$. Since $(30+v)(11-v)\geq310$ on $[0,1]$,
\[
 [C-R(30)]\ln 2
 \leq \frac{97}{3}\int_0^1\frac{v(1-v)}{(30+v)(11-v)}\,\mathrm dv
 \leq \frac{97}{3\cdot310\cdot6}.
\]
Since $19/1000-97/5580>2\times10^{-3}\ln 2$, we obtain
$R(30)+G_{30}-C>2\times10^{-3}$ bits per use. Here $C>0$,
so $T(N)\leq C$ and this same choice of probe remains advantageous
at every budget $N\geq30$.

For an example in which $R(N)+G_N$ approaches $C$ only at infinite energy, consider
the channel with $\eta=1/2$ and $n=1/100$, for which $w=1/200$ and $C=1-g(1/100)>0$.
The preceding geometric bound on the summand at $X=x$ holds for
every $N>0$. Taking $z=51$ gives $\Xi(z)=3/4$ and $q(z)=103/153<1$.
Summing over $x$ yields
\[
 G_N\ln 2\le
 \frac{1}{2(z-1)\Xi(z)^2[1-q(z)](1+N)^2}
 =\frac{34}{625(1+N)^2}.
\]
For the TMSV, $p_0=(1+N)^{-1}$ and $r=n/(1+n)=1/101$.
For comparison with the gain, we need a lower bound on the RCI deficit
that remains valid at small $N$. The integral estimate in Eq.~\eqref{eq:F5}
is in nats, so it gives
\[
 [C-R(N)]\ln 2
 \ge \frac{\eta(1-r)}{6(d+\eta/4)(1+N)}
 =\frac{40}{303(1+N)}.
\]
Since $34/625<40/303$, the gain is strictly smaller than the
deficit at every finite energy. Together with the large-$N$ limit,
this proves that the supremum is approached only at infinite energy:
\begin{equation}\label{eq:B4}
 R(N)+G_N<C\quad(0<N<\infty),\qquad
 \sup_{N>0}\bigl[R(N)+G_N\bigr]=C .
\end{equation}
It remains to check whether discarding negative-yield sectors or
interchanging the parties changes this conclusion.

\subsection{Gain from discarding sectors with negative yield}\label{sec:clipping}

Equation~\eqref{eq:3} counts the better of the two signed hashing
rates in each sector. We now quantify the extra yield from replacing
a negative rate by zero. Fix $0<w<\eta<1$ and take both probes at
the prescribed energy $N$. Here $p_\delta$ and $\sigma_\delta$
refer to the sectors of the uncut state $\Omega_N^{\otimes 2}$. Put
\[
 I_\delta=\max\{I_R(\sigma_\delta),I_C(\sigma_\delta)\},\qquad
 \Gamma_N=\frac12\sum_\delta p_\delta[-I_\delta]_+ .
\]
After subtracting the merging cost, the signed yield per use is
$R(N)+G_N+\Gamma_N$. We will show that
\begin{equation}\label{eq:B5}
 Q_2(N)\geq [R(N)+G_N+\Gamma_N]_+,\qquad
 \Gamma_N=O_{\eta,n}(N^{-2})\quad(N\to\infty).
\end{equation}
The outer positive part allows the parties to idle if the total
yield is negative. The estimate concerns this choice of probe energy.
A larger budget also permits the use of lower-energy probes.

\emph{Removing the cutoff.}---At cutoff $K$ denote the conditional
sector probabilities and states by $p_{\delta,K}$ and $\sigma_{\delta,K}$.
Write $w_{\delta,K}=s_Kp_{\delta,K}$ for their probabilities per
original pair and $I_{\delta,K}$ for the corresponding better signed
rate. Since $[I_{\delta,K}]_+=I_{\delta,K}+[-I_{\delta,K}]_+$, the
additional yield per original use is
$\tfrac12\sum_\delta w_{\delta,K}[-I_{\delta,K}]_+$.
For fixed $N$ and $\delta$ with $p_\delta>0$,
$w_{\delta,K}\to p_\delta$ and $\sigma_{\delta,K}\to\sigma_\delta$
in trace norm. The mean total photon number in that sector is at
most $2(N+y)/w_{\delta,K}$, so energy-constrained continuity gives
$I_{\delta,K}\to I_\delta$~\cite{Winter2016}.

To pass to the full sum, let
$p=\sum_{|\delta|>m}w_{\delta,K}\leq\Pr(|D|>m)$.
Since $[-I_{\delta,K}]_+\leq S(\sigma_{\delta,K})$, the maximum
entropy of four modes at fixed total energy and concavity of $g$ give
\[
 \sum_{|\delta|>m} w_{\delta,K}[-I_{\delta,K}]_+
 \leq \sum_{|\delta|>m} w_{\delta,K} S(\sigma_{\delta,K})
 \leq 4p\,g\!\left(\frac{2(N+y)}{4p}\right).
\]
The right-hand side is zero by continuity at $p=0$ and tends to
zero uniformly in $K$ as $m\to\infty$. Combining this convergence
with Eq.~\eqref{eq:B3} and the seed construction proves the rate
bound in Eq.~\eqref{eq:B5}.

\emph{Spectrum at fixed difference.}---Undo the two squeezers of
Appendix~\ref{app:A}. This preserves the photon-number difference
because squeezing creates or annihilates photons in pairs.
The thermal totals $U,V$ on the two sides are now independent sums
of two geometric counts with respective per-mode means
$a=N-\vartheta$ and $b=y-\vartheta$. Thus $D=V-U$.

Condition on $D=\delta$, put $k=|\delta|$ and use a subscript $\delta$
for conditional quantities. The smaller thermal total $J=\min(U,V)$
labels a spectral mixture, with no measurement required. At $J=j$
the totals are $j$ and $j+k$ in the order fixed by the sign of
$\delta$. All $(j+1)(j+k+1)$ number states are equally probable.
Hence
\[
 \Pr_\delta(J=j)\propto (j+1)(j+k+1)\tilde r^j,\qquad
 \tilde r=\frac{ab}{(1+a)(1+b)}\leq r=\frac{n}{1+n}<1.
\]
Indeed, $b(1+a)=w(1+N)$ and $1+a=d(1+N)+\eta+b-w>d(1+N)$,
so $b\leq n$. Dividing the weights by $k+1$ gives one at zero and
at most $(j+1)^2\tilde r^j$ at $j$. In particular,
\[
 \Pr_\delta(J=0)\geq\frac{(1-r)^3}{1+r}=:c_n>0,\qquad
 \mu_\delta:=\mathbb E_\delta J\leq
 \sum_{j\geq0}j(j+1)^2\tilde r^j=\frac{2\tilde r(2+\tilde r)}{(1-\tilde r)^4}.
\]
The geometric law maximizes entropy at fixed mean. Since
$j+k+1\leq(j+1)(k+1)$ and $\ln(1+j)\leq j$, we obtain
\[
 S(\sigma_\delta)=H_\delta(J)+\mathbb E_\delta\log[(J+1)(J+k+1)]
 \leq\log(k+1)+g(\mu_\delta)+\frac{2\mu_\delta}{\ln2}.
\]
The last two terms are uniformly bounded at fixed $n$.

\emph{Entropy of the larger marginal.}---Write $Z=\min(X,Y)$ for
the smaller total after squeezing. Uniformity within each marginal
photon sector gives
\[
 \max\{S((\sigma_\delta)_A),S((\sigma_\delta)_B)\}
 =H_\delta(Z)+\mathbb E_\delta\log(Z+k+1)
 \geq H_\delta(Z)+\log(k+1).
\]
It therefore suffices to show that $H_\delta(Z)$ grows without bound as
$k$ increases. Consider the component $J=0$. The $k$ photons are
split between two modes, each paired with a vacuum mode. A two-mode
squeezer with a vacuum auxiliary input acts on the occupied arm as
a quantum-limited amplifier of gain $\cosh^2s$~\cite{ivan}.
The smaller total counts the added photons. The amplifier law in
Appendix~\ref{app:C} therefore gives, for every split,
\[
 \mathbb E_\delta[z^Z\mid J=0]
 =\left(\frac{1-h}{1-hz}\right)^{k+2},\qquad
 h=\tanh^2s=\frac{\vartheta}{H-\vartheta}\longrightarrow\eta .
\]
This sum of $k+2$ independent geometric counts has variance
$(k+2)h/(1-h)^2$. Its law is log-concave because the ratio of successive probabilities
$h(t+k+2)/(t+1)$ decreases with $t$. For a discrete log-concave
law of variance $v$, Aravinda's bound~\cite{Aravinda2024} gives
a largest probability at most $(1+v)^{-1/2}$. The Shannon entropy
is at least the negative logarithm of this probability. Using
concavity under mixing over $J$ gives
\[
 H_\delta(Z)\geq\frac{c_n}{2}
 \log\!\left(1+\frac{(k+2)h}{(1-h)^2}\right).
\]
Since $h\to\eta>0$, only finitely many values of $k$ can give
$I_\delta<0$, uniformly for all sufficiently large $N$.

\emph{Remaining sectors.}---For each such $k$, independence gives
\[
 p_\delta=\sum_{v\geq0}\Pr(V=v)\Pr(U=v-\delta)
 \leq \frac{2b+k+1}{(1+a)^2}=O_{\eta,n,k}(N^{-2}).
\]
Here $\Pr(U=u)\leq(u+1)/(1+a)^2$ for $u\geq0$, $b\leq n$ and
$a=dN+b-w$. The joint entropy bound controls $[-I_\delta]_+$ on
these finitely many sectors. This proves Eq.~\eqref{eq:B5}.
The total increment $G_N+\Gamma_N$ is therefore of order $N^{-2}$
at prescribed probe energy, and the signed yield still approaches
$C$ from below.

\subsection{The counterexample with both transfer directions}

We first give a sufficient condition under which no sector of the
uncut state $\Omega_N^{\otimes2}$ needs to be discarded: every preferred
sector yield is strictly positive. At a fixed cutoff that strict
positivity can fail, since $\delta=K$ forces $X=0$ and $Y=K$, and the
preferred yield is then zero. For $N>0$ and $0<w<\eta<1$,
\[
 \frac r\eta\leq\frac1{50}\quad\Longrightarrow\quad
 I_\delta>0\ \text{for every }\delta,\qquad \Gamma_N=0 .
\]
To compare the spectral weights with the squeezing, use
$a(1+b)=(d+w)N$, $b(1+a)=w(1+N)$ and
$\vartheta(H-\vartheta)=\eta N(1+N)$. Since $d+w<1$,
\[
 \frac{\tilde r}{h}=\frac{(d+w)w}{\eta}
 \left(\frac{1+b+N}{1+b+(d+w)N}\right)^2
 \leq\frac{w}{\eta(d+w)}=\frac r\eta .
\]
Thus $\tilde r\leq h/50<1/50$. The preceding mean bound now gives
$\mu_\delta\leq5\tilde r\leq h/10$, so $\Pr_\delta(J=0)\geq1-\mu_\delta\geq9/10$.

For the next two estimates use nats, writing $g_{\mathrm e}(u)=g(u)\ln2$.
The joint entropy bound and $g_{\mathrm e}(u)\leq u[1+\ln(1+1/u)]$
give
\[
 (\ln2)S(\sigma_\delta)-\ln(k+1)
 \leq g_{\mathrm e}(\mu_\delta)+2\mu_\delta
 \leq\frac h{10}(3+\ln11-\ln h).
\]
In the component $J=0$, conditioning on all but one of the $k+2$
geometric counts bounds the entropy of $Z$ from below by that of
one count. Concavity then gives
\[
 (\ln2)H_\delta(Z)\geq\frac9{10}g_{\mathrm e}\!\left(\frac h{1-h}\right)
 =\frac9{10}\left[-\ln(1-h)-\frac{h\ln h}{1-h}\right]
 \geq\frac{9h}{10}(1-\ln h).
\]
The larger marginal entropy in nats is at least
$\ln(k+1)+(\ln2)H_\delta(Z)$. Subtracting the joint entropy yields
$(\ln2)I_\delta\geq h(6-\ln11-8\ln h)/10>0$.

For the channel in Eq.~\eqref{eq:B4}, $\eta=1/2$ and $n=1/100$, so
$r/\eta=2/101<1/50$. Exchanging the parties just relabels the
sectors by $\delta\mapsto-\delta$ and preserves their preferred
rates. Thus $\Gamma_N=0$ for both choices of sender of the photon
register. For $N\geq n$ the interchanged bound is no larger than
$R(N)+G_N$. For $0<N\leq n$ we have $y\leq n$ and
$\log_2(1+X)\leq X$ for integer $X\geq0$. In bits per use,
\[
 I_C(\Omega_N)+G'_N\leq g(y)+\tfrac12\mathbb E X
 \leq g(n)+n<0.1<C=1-g(n).
\]
It follows from Eq.~\eqref{eq:B4} that
\begin{equation}\label{eq:B6}
 \sup_{N>0}
 \left[\max\{R(N)+G_N,\,I_C(\Omega_N)+G'_N\}+\Gamma_N\right]_+=C .
\end{equation}
Neither rate attains $C$ at finite energy, and time sharing cannot
increase their supremum. This conclusion concerns the two explicit
rates after removal of the photon cutoffs. Theorem~\ref{thm:2}
establishes $Q_2>C$ for this same channel.

The same behaviour occurs at every fixed transmissivity once the noise is
weak enough. Taking $z=1+1/(2n)$ in the geometric bound of the
preceding subsections, which is admissible since $1/(2n)<1/w$, gives
$\Xi(z)=(1+\eta)/2$ and $1-q(z)=d(z-1)/[2z\Xi(z)]$, and hence
\[
 G_N\ln2\le\frac{4n(1+2n)}{d(1+\eta)(1+N)^2}.
\]
This coefficient tends to zero with $n$, whereas the coefficient
$\eta(1-r)/[6(d+\eta/4)]$ in the lower bound on the deficit does not.
The conditions $r/\eta\le1/50$ and $g(n)+n<C$ also hold for sufficiently
small $n>0$, so Eqs.~\eqref{eq:B4} and~\eqref{eq:B6} hold for every such
channel.

\section{The low-energy protocol and the data of Fig.~\ref{fig:rates}}\label{app:C}

We first derive the photon-number law behind the photon-difference bounds.
The low-energy protocol rests on a different measurement. Conditioning on a
single photon on each side leaves its position undetermined; the two positions
carry entanglement, and a recursive search recovers several such pairs from
one large block.

\subsection{Photon-number statistics}

The thermal attenuator is equivalent to pure loss of
transmissivity $\alpha=\eta/\gamma$ followed by a quantum-limited amplifier of gain
$\gamma=1+w$~\cite{ivan}. Both stages map number states to mixtures of number states. Loss
removes $\ell$ of $i$ photons with probability
$\binom{i}{\ell}(1-\alpha)^\ell\alpha^{i-\ell}$, and the amplifier adds $s$ photons to $j$
with probability $\binom{j+s}{s}w^s/\gamma^{j+s+1}$. For two copies, therefore, given $X=x$
the number of surviving photons is binomial,
$J_{\mathrm{surv}}\sim\operatorname{Bin}(x,\alpha)$, and $Y=J_{\mathrm{surv}}+N_{\mathrm{add}}$, where $N_{\mathrm{add}}$
is negative binomial of order $J_{\mathrm{surv}}+2$ with success probability $1/\gamma$.
Indeed, the generating functions for added photons in the individual modes
multiply, so the conditional generating function is
$\mathbb E[z^{N_{\mathrm{add}}}\mid J_{\mathrm{surv}}=j]=\Xi(z)^{-(j+2)}$, with
$\Xi(z)=1+w-wz$ as in Appendix~\ref{app:B}. Averaging over the binomial law gives
\[
 \mathbb E[z^Y\mid X=x]=\Xi(z)^{-2}
 \left(1-\alpha+\frac{\alpha z}{\Xi(z)}\right)^x
 =\frac{[d+w+(\eta-w)z]^x}{\Xi(z)^{x+2}} .
\]
The final form explains the alternative factorization in Appendix~\ref{app:B}. A
binomial variable with $x$ trials and success probability $\eta-w$ and an
independent negative binomial variable of order $x+2$ with success probability
$1/\gamma$ sum to a variable with the law of $Y$ given $X=x$.

For the parameters of Fig.~\ref{fig:rates}, we evaluate $G_N$ by summing over $x\leq440$ and retaining values up to
180 for the independent negative binomial variable. The geometric
estimate of Appendix~\ref{app:B} with $z=3$ and $q(3)=8/9$ bounds
the contribution from $x>440$ uniformly in $N$. With $u=N/(1+N)$,
that contribution is at most
\[
 \frac{(1-u)^2[uq(3)]^{441}}{4\Xi(3)^2[1-q(3)]\ln 2}
 < 2.70\times10^{-28},
\]
where $(1-u)^2u^{441}$ is maximal at $u=441/443$.
For $N<n$ we use the difference of marginal entropies in
Appendix~\ref{app:B}, summing each photon total through 100.
For $N\geq n$ the original direction already gives the larger
bound, with equality at $N=n$.

\subsection{Recursive bisection of a block of modes}

We apply the idea of Schmidt projection~\cite{bbps} by
measuring local photon totals~\cite{duan}. Viewed before transmission, Alice's
one-photon projection prepares the one-photon case of the maximally
entangled input of fixed total photon number in
Ref.~\cite[Eq.~(S177)]{MeleLamiGiovannetti2025}. Here $l_*$ denotes the depth of the binary tree.
In each block of $M=2^{l_*}$ outputs the parties
measure their total photon numbers and exchange the results. If either has no photon, the
block is discarded. If each has exactly one, it is kept. Otherwise it is divided into
halves and the procedure repeated on each, stopping short of single modes, which carry no
entanglement once their numbers are known. With $z=[(1+N)\gamma]^{-1}$ and, for $m=2^l$,
$A_m=\alpha+(1-\alpha)mw$, a fresh block of $m$ outputs gives the outcome $(1,1)$ with
probability $p_m=mNz^{m+1}A_m$, and its conditional state and fidelity are
\[
 \sigma_m=\frac{\alpha\Phi_m+(1-\alpha)mw\,I_{m^2}/m^2}{A_m},\qquad
 f_m=\Tr(\Phi_m\sigma_m)=\frac{\alpha+(1-\alpha)w/m}{A_m}.
\]
To see this, note that Alice's projection prepares a maximally entangled one-photon state
of rank $m$. Specifically, the probability of Alice's outcome is
$mN/(1+N)^{m+1}$. Writing $\ket{1_i}$ for a photon in mode $i$ and vacuum
elsewhere, $\Phi_m$ is the projector onto
$m^{-1/2}\sum_{i=1}^m\ket{1_i}_A\ket{1_i}_S$ before transmission, with $S$
replaced by $B$ at the output. Two paths yield one photon at Bob. The signal
photon survives with no photon added, with probability $\alpha/\gamma^{m+1}$.
Alternatively, it is lost and a single added photon falls uniformly on Bob's
modes, with probability $(1-\alpha)mw/\gamma^{m+1}$. In this case the
loss environment records the original mode, leaving Alice with the maximally
mixed state. Bob's added photon is independent of that mode. These alternatives
give the two terms in $\sigma_m$.

For a potential node below the root with totals $(1,1)$, retention occurs
exactly when its sibling is non-empty on at least one side. An empty sibling
would cause the search to stop at or above the parent. A non-empty sibling
forces every ancestor to split. The probability of joint vacuum in a single
mode pair is $z$, so the sibling is non-empty with probability $1-z^m$.
Once the node's totals are fixed, the ancestor projections constrain only
other modes. The retained state is therefore still $\sigma_m$. Counting the $M/m$ possible nodes gives $p_m(1-z^m)/m$ retained
states per use below the root and $p_M/M$ at the root. With $B_l$ ebits per retained copy
of $\sigma_{2^l}$, the rate per use is
\[
 R_{l_*}=Nz\sum_{l=1}^{l_*} c_m z^m A_m B_l,\qquad m=2^l,\quad c_M=1,\quad c_m=1-z^m\ (m<M).
\]
For each fixed $l_*$ the parties can group the retained copies by node across
independent trees. This justifies applying a distillation rate at each node
and summing the yields, even when retention events in one tree are correlated.

\subsection{Correcting a prefix of the Bell labels}

Once the position of the photon is encoded in $l$ qubits,
$\sigma_m$ is diagonal in the product Bell basis, the identity label having probability
$f=f_m$ and all others being equally likely. The label is a string of
$l$ symbols from $\{I,X,Y,Z\}$, now denoting Pauli operators.
After the first non-identity symbol, every suffix is equally probable, so
the remaining pairs are maximally mixed. To recover the useful pairs, the parties identify
the first non-identity position $j$ and the Pauli operator there. They correct
that error and retain the first $j$ pairs, or all $l$ pairs when there is no error.
The record $J$ of this procedure is either \lq no error\rq, of probability $f$, or a
position $j$ together with one of three Pauli operators, each of probability
$(1-f)4^{l-j}/(4^l-1)$. Write $h_2$ for the binary entropy in bits. Given an error, the
mean position is $e=4/3-l/(4^l-1)$, obtained by summing
$3j4^{l-j}/(4^l-1)$ over $j$.

At position $j$, breeding~\cite{Bennett1996} uses fresh auxiliary ebits to
read bilateral parities across the copies with a clean prefix. Each parity
costs one ebit. Random parities distinguish typical strings at an asymptotic
cost equal to the conditional entropy of the next symbol per active copy.
The record $J$ determines all symbols read up to stopping. The chain rule
therefore gives the total cost per initial copy as
$H(J)=h_2(f)+(1-f)[2e+\log_2(1-4^{-l})]$. Subtracting this
from the mean number of pairs kept, $lf+(1-f)e$, and clipping gives
\[
 B_l=\left[lf-h_2(f)-(1-f)\left(\frac43-\frac{l}{4^l-1}+\log_2(1-4^{-l})\right)\right]_+.
\]
For $l=1$ this formula reduces to
$B_1=[1-h_2(f)-(1-f)\log_2 3]_+$, the usual hashing rate for
a Bell-diagonal state with three equally likely errors.

For $M=2$ and $N>0$ the projection succeeds with probability $p_2>0$.
The inequality $f_2>1/2$ is equivalent to $\alpha>(1-\alpha)w$, or $w<\eta$.
For a two-qubit isotropic state of fidelity $f>1/2$, a recurrence
round followed by twirling maps $f$ to
\[
 f'=\frac{f^2+(1-f)^2/9}{f^2+2f(1-f)/3+5(1-f)^2/9}.
\]
The denominator is the success probability. Since $f^{\prime}>f$ for $1/2<f<1$
and $1$ is fixed, iteration drives $f$ to one,
so after finitely many rounds the hashing rate
$1-h_2(f)-(1-f)\log_2 3$ is positive. Each round retains a positive
fraction of pairs, hence the overall rate is positive~\cite{recurrence,Bennett1996}. This also supplies the first
auxiliary ebits on a vanishing fraction of the outputs. Each subsequent batch replenishes
them as in Appendix~\ref{app:B}.

\subsection{Sampling and time sharing in Fig.~\ref{fig:rates}}

Figure~\ref{fig:rates} uses $\eta=0.8$ and $\bar n=0.1$, at 281 logarithmically
spaced energies between $10^{-4}$ and $10^3$ and 81 evenly spaced energies between $0.02$
and $0.1$. The grids share $N=0.1$, giving 361 distinct energies.
At each energy we take the largest of $R(N)+G_N$, $I_C(\Omega_N)+G'_N$
and $\max_{1\leq l_*\leq40}R_{l_*}$, and replace a negative maximum by zero.
The two photon-difference bounds plotted here omit the sector
correction $\Gamma_N$ of Eq.~\eqref{eq:B5}. We then take
the upper concave envelope of the sampled values and the origin.
For $a<N<b$, using a fraction $(b-N)/(b-a)$ of the transmissions
at energy $a$ and the rest at $b$ attains the chord between the two
rates under the mean constraint. A uniformly random permutation of
all uses gives the same mean energy at each position. At $a=0$ the
lower-energy block consists of vacuum inputs.

Before time sharing, we find numerically that bisection gives the
largest rate up to a crossover at $N\simeq1.43\times10^{-2}$.
The photon-difference bound with the parties interchanged then
dominates up to $N=n=0.1$. The equality of the two directions at
$N=n$ is exact by Appendix~\ref{app:B}. At all higher sampled energies
$R(N)+G_N$ is the largest of the three bounds.

By Appendix~\ref{app:A}, the time-shared benchmark follows the tangent
from the origin to the RCI curve up to the point of contact $N_*$,
then coincides with $R(N)$. For the channel of Fig.~\ref{fig:rates},
$N_*R'(N_*)=R(N_*)$ gives $N_*\simeq0.136$ and
$R(N_*)/N_*\simeq1.87$.

The chords between sampled energies are achievable by time sharing,
but a chord can fall below the continuous benchmark between its endpoints.
For a guarantee at every positive energy $N$, put $x=\max\{N,N_*\}$. Using the
photon-difference protocol at energy $x$ on a fraction $N/x$ of the
uses and idling on the rest gives
\[
 \frac{N}{x}\bigl[R(x)+G_x\bigr]=T(N)+\frac{N}{x}G_x>T(N).
\]
The parties can use the larger of this rate and the sampled envelope
wherever the latter is defined. At $N=0$ both the achievable rate
and the benchmark are zero.

\section{State merging and a finite test}\label{app:D}

The proof of Theorem~\ref{thm:2} has four steps. Here we derive a lower bound on
the change in the hashing yield caused by a test on Alice's registers.
Appendix~\ref{app:E} constructs a test whose gain is proportional to the vacuum
probability of the input. Appendix~\ref{app:F} chooses an input whose RCI deficit
is smaller than this gain. Appendix~\ref{app:G} then fixes finite registers and
applies the coding theorems. Appendix~\ref{app:H} treats pure loss separately.
For the quantitative bound of Theorem~\ref{thm:4}, Appendices~\ref{app:I} and~\ref{app:J} reuse the
entropy estimate below with a different test. Appendix~\ref{app:K} gives a finite
example and Appendix~\ref{app:L} bounds the gain of that family of tests.

\subsection{Conventions and the benchmark}

We first determine the supremum of the RCI over finite-energy inputs.
We then express the RCI as the sum of the signed yields of merging
and reverse hashing. Alice's test changes only the second yield.

In Appendices~\ref{app:D}--\ref{app:L} we measure entropies and entanglement in nats unless otherwise stated. Dividing by
$\ln 2$ gives the corresponding number of ebits. We use $n=\bar n$,
$d=1-\eta$, $g_{\mathrm e}(n)=(n+1)\ln(n+1)-n\ln n$,
$R_{\mathrm e}=-\ln d-g_{\mathrm e}(n)=C\ln 2$, $r=n/(1+n)$ and $\tau_j=(1-r)r^j$.
The bath state is $\tau=\sum_j\tau_j\ket{j}\bra{j}$. We write
$\hat D(z)=\exp(za^\dagger-\bar z a)$, where $a$ is the annihilation operator
of the mode indicated by the subscript. For the two input creation
operators we adopt the convention
\begin{equation}\label{eq:D1}
  s^\dagger\longmapsto\sqrt{\eta}\,b^\dagger-\sqrt d\,e^{\prime\dagger},
  \qquad
  e^\dagger\longmapsto\sqrt d\,b^\dagger+\sqrt{\eta}\,e^{\prime\dagger}.
\end{equation}
Here $s$ is the signal and $e$ the bath, purified by $F$ as
$\sum_j\sqrt{\tau_j}\ket{j,j}_{eF}$. Bob receives $B$. The complementary
channel $\mathcal E$ outputs both the unused port $E'$ and the purifier
$F$, jointly denoted by $E$. The marginal on $F$ is fixed by the bath
even when $E'$ and $F$ are correlated.

For $k$ uses, with tensor powers of channels left implicit, we will use
the comparison operator
\begin{equation}\label{eq:D2}
  \Omega=\mathcal E(I)=d^{-k}I_{E'}\otimes\tau_F^{\otimes k}.
\end{equation}
This operator is unnormalized and distinct from the two-mode state
$\Omega_N$ of the main text. To prove Eq.~\eqref{eq:D2}, resolve the
input identity as $\int\ket{z}\bra{z}\,\mathrm d^{2k}z/\pi^k$.
Relative to vacuum input, a coherent input $z$ displaces $E'$ by
$-\sqrt d\,z$. Weyl orthogonality~\cite{weyl} gives
\[
 \int \hat D_{E'}(\zeta)M_{E'F}\hat D_{E'}(\zeta)^\dagger
        \frac{\mathrm d^{2k}\zeta}{\pi^k}
 = I_{E'}\otimes\Tr_{E'}M_{E'F}
\]
for the complementary output $M$ of the vacuum. The change of variable
$\zeta=-\sqrt d\,z$ supplies $d^{-k}$. The identity holds as a positive
form by integration on finite vectors and monotone limits. In the same
fashion the channel to $B$ takes $I$ to $\eta^{-k}I_B$.

Let $\theta$ be any finite-energy signal on $k$ modes, possibly
correlated, and let $\rho=\mathcal E(\theta)$. Its signed RCI is
$S(\theta)-S(\rho)$. Equation~\eqref{eq:D2} shows that
$\mathcal E(I)$ is bounded, so $\mathcal E$ is regular in the sense
of Holevo~\cite{HolevoGain}. Since $\theta$ has finite entropy, his
entropy-gain inequality gives
\begin{equation}\label{eq:D3}
 S(\theta)-S(\rho)\leq \Tr\rho\ln\Omega
 =-k\ln d-k g_{\mathrm e}(n)=kR_{\mathrm e}.
\end{equation}
The equality uses $\rho_F=\tau^{\otimes k}$ on the occupied support.
Conversely, by subadditivity on $E'F$ a thermal signal of mean $N$
has RCI at least
$g_{\mathrm e}(N)-g_{\mathrm e}(dN+\eta n)-g_{\mathrm e}(n)\to R_{\mathrm e}$.
Thus $R_{\mathrm e}$ is the supremum per use over all finite-energy inputs
without a common energy bound.

\subsection{The signed yield}

We describe the coding operations first for finite registers.
Appendix~\ref{app:G} shows how to reach this setting with a strict rate margin.
Alice holds the purifying register $A$ of the signal. Bob applies an
isometry $B\to TQ$. Write $\ket{\Psi}_{ATQE}$ for the resulting pure
state, $\sigma=\Tr_{AT}\ket{\Psi}\bra{\Psi}$ and
$\rho=\Tr_Q\sigma$. The last state is unchanged by Bob's isometry. Table~\ref{tab:registers}
shows where the registers reside at each stage. Merging changes the
assignment of $T$ while preserving its correlations with the entire
reference $QE$, including the qubit that Bob keeps.

\begin{table}[htb]
\caption{\label{tab:registers}Distribution of registers before Alice's test.
The last two rows describe the same ideal pure state. The entanglement
consumed or produced by merging is accounted for separately.}
\begin{ruledtabular}
\begin{tabular}{lccc}
Stage & Alice & Bob & Environment\\
\hline
After transmission & $A$ & $B$ & $E'F$\\
After Bob's isometry & $A$ & $TQ$ & $E'F$\\
After ideal merging & $AT$ & $Q$ & $E'F$\\
\end{tabular}
\end{ruledtabular}
\end{table}

Bob merges $T$ into Alice's laboratory with side information $A$
and reference $QE$~\cite{Merging2007}. In the ideal output,
$S(AT)=S(QE)$ and $S(ATQ)=S(E)$ by purity. This gives the signed yields
\[
 \begin{aligned}
 \text{merging}\quad &-S(T|A)=S(A)-S(\sigma),\\
 \text{reverse hashing}\quad &-S(Q|AT)=S(\sigma)-S(\rho).
 \end{aligned}
\]
Reverse hashing uses classical communication from Bob to
Alice~\cite{DevetakWinter2005}. A negative hashing rate can always be
replaced by zero. Keeping its sign for the calculation makes the
intermediate entropy $S(\sigma)$ cancel, giving Eq.~\eqref{eq:6}.

Alice now tests $AT$ after merging and announces whether to keep the
copy. A click removes a substate $X$ of $QE$. The complementary outcome
leaves $Y=\sigma-X$ with probability $p_{\mathrm{surv}}=\Tr Y$. Define
\[
 s(Y)=-\Tr Y\ln Y,\qquad Y_E=\Tr_Q Y,\qquad
 \mathsf h(Y)=s(Y)-s(Y_E).
\]
The terms $-p_{\mathrm{surv}}\ln p_{\mathrm{surv}}$ cancel in the difference, giving
$\mathsf h(Y)=p_{\mathrm{surv}}S(Q|E)_{Y/p_{\mathrm{surv}}}$ for $p_{\mathrm{surv}}>0$, with value zero for $p_{\mathrm{surv}}=0$.
The survival outcome has one Kraus operator, so its normalized joint
state on $ATQE$ is pure. Conditional-entropy duality on that state
gives $-S(Q|AT)=S(Q|E)$. The signed hashing yield per initial copy
is therefore $\mathsf h(Y)$, with the survival probability already
included. The merging yield is unchanged, so the total change is
\begin{equation}\label{eq:D4}
  \Delta=\mathsf h(\sigma-X)-\mathsf h(\sigma).
\end{equation}
When several labels are retained with the same hashed register, the
sum of their conditional yields is bounded above by $\mathsf h$ of
their sum, by concavity of conditional entropy~\cite{ssa}. Branches
assigned zero yield can be counted as discards. In particular, applying
this inequality to $X$ and $\sigma-X$ gives, for a qubit $Q$,
\[
 \Delta\leq-\mathsf h(X)\leq(\ln2)\Tr X ,
\]
since the conditional entropy of a qubit is bounded below by $-\ln2$.

\subsection{The two sides of the entropy estimate}

The first variation of Eq.~\eqref{eq:D4} identifies a useful test.
To certify a strictly positive gain we also need a bound at non-zero
test strength. Write $W=\ln\sigma-I_Q\otimes\ln\rho$ as a form on
$\operatorname{supp}\sigma$ wherever both logarithmic expectations
are finite, and define
\[
  D_+(U\|V)=\Tr U(\ln U-\ln V)-\Tr U+\Tr V.
\]
For $u=\Tr U$ and $v=\Tr V$ positive this is
$uD(U/u\|V/v)+u\ln(u/v)-u+v$, where $D$ is the usual relative entropy.
The scalar contribution is non-negative and unchanged by trace-preserving
channels. Thus $D_+$ is non-negative and obeys data processing, with the
usual limiting convention at zero. Substituting
$s(Y)=-\Tr Y\ln\sigma-D_+(Y\|\sigma)+\Tr X$ and the corresponding
identity for $Y_E$ in Eq.~\eqref{eq:D4} gives
\begin{equation}\label{eq:D5}
  \Delta=\Tr XW-D_+(Y\|\sigma)+D_+(Y_E\|\rho).
\end{equation}
Partial trace can only decrease $D_+$, so $\Tr XW$ is an upper bound.

For the lower bound let $X=\beta Z$ with $0\leq Z\leq\sigma$,
$0<\beta<1$ and $z=\Tr Z$. Imagine a classical flag that selects the
states $Z/z$ and $(\sigma-Z)/(1-z)$. The same preparation channel
maps the mass vectors $((1-\beta)z,1-z)$ and $(z,1-z)$ to $Y$ and
$\sigma$, respectively. The states can overlap. Data processing from
the classical flag gives, omitting zero terms,
\begin{equation}\label{eq:D6}
  0\leq D_+(Y\|\sigma)\leq zf(\beta),
  \qquad
  f(\beta)=\beta+(1-\beta)\ln(1-\beta)
           =\sum_{j\geq2}\frac{\beta^j}{j(j-1)}.
\end{equation}
The coefficients sum to one and each is at most $1/2$. Hence
$f(\beta)\leq\beta^2$ and $f(\beta)\leq\beta^2/[2(1-\beta)]$.
This proves Eq.~\eqref{eq:7} directly on the occupied support.
The full-rank construction in Ref.~\cite[Theorem~2]{Vempati2021}
motivates the logarithmic expression. The bound here requires no
full-rank assumption. The quadratic remainder allows a finite test
strength whenever the linear term is positive.

\subsection{A test specified by a column of the state}

The state $\sigma$ is on $QE$, whereas Alice can act only on $AT$.
The purification provides an explicit way to implement the desired
subtraction. For a unit vector $u$ in $QE$ and a scalar
$t\geq\braket{u|\sigma|u}$ with $t>0$, put
\begin{equation}\label{eq:D7}
  \ket{\chi}=(I_{AT}\otimes\bra{u})\ket{\Psi},
  \qquad v=\sigma u/t,\qquad Z=t\ket{v}\bra{v}.
\end{equation}
Here and below an outer product does not imply that its vector is
normalized. Alice uses the click effect $\beta\ket{\chi}\bra{\chi}/t$
on $AT$, which is valid since $\|\chi\|^2=\braket{u|\sigma|u}\leq t$.
Contracting the purification a second time gives
$(\bra{\chi}\otimes I_{QE})\ket{\Psi}=\sigma u$, so the click
substate is $\beta Z$, and
\[
  Z=\sqrt{\sigma}\left(\frac{\sqrt{\sigma}\ket{u}\bra{u}\sqrt{\sigma}}{t}\right)
    \sqrt{\sigma}\leq\sigma.
\]
For survival Alice applies the positive square root of the complementary
effect. The choice of $u$ determines a local operation through
$\ket{\chi}$ and requires no access to $QE$.

For one use of a number-diagonal signal with $p_a\leq p_0$,
Eq.~\eqref{eq:D2} gives $\rho\leq(p_0/d)I_{E'}\otimes\tau_F$.
Set $t=p_0\tau_1/d$ for $n>0$. Since $\tau_j/\tau_1=r^{j-1}$, we have
$\rho/t\leq I_{E'}\otimes r^{N_F-1}$, where $N_F$ is the number operator
of $F$. Rescaling both $\sigma$ and $\rho$ by $1/t$ leaves $W$
unchanged. With $\ell=\ln(1/r)$ and $\alpha=\braket{u|\sigma|u}/t$,
\begin{align}
  -\braket{v|I_Q\otimes\ln(\rho/t)|v}
    &\geq\ell\braket{v|(N_F-1)|v},\notag\\
  \braket{v|\ln(\sigma/t)|v}
    &\geq\|v\|^2-t\braket{v|\sigma^+|v}=\|v\|^2-\alpha.
    \label{eq:D8}
\end{align}
The first line follows by operator monotonicity of the logarithm and
multiplication by $-1$. The second follows from $\ln y\geq1-y^{-1}$
on the support. Here $\sigma^+$ is the inverse on the support, with
$t\braket{v|\sigma^+|v}=t^{-1}\braket{u|\sigma\sigma^+\sigma|u}$.
This computation defines the inverse quadratic form even when
eigenvalues accumulate at zero.

For the uncut state, both $S(\sigma)$ and $S(\rho)$ are finite
because the signal has finite energy and $Q$ is finite dimensional.
For any $0\leq X\leq\sigma$, spectral truncation of the negative
logarithms followed by monotone convergence gives
\[
 \Tr X(-\ln\sigma)\leq S(\sigma),\qquad
 \Tr X_E(-\ln\rho)\leq S(\rho).
\]
The substates have finite entropy by concavity, so Eq.~\eqref{eq:D5}
still holds. Taking $X=t\ket v\bra v$ puts $v$ in both form domains.
For the first line of Eq.~\eqref{eq:D8} add $\epsilon I$ to both
operators on the full space $E'F$ before taking logarithms. As
$\epsilon\downarrow0$ the logarithms decrease from a common upper
bound. The smaller expectation has a finite limit, hence so does the
larger one. This works even when a finite Schmidt support is not
spanned by number states.

\section{The coherent vacuum flag}\label{app:E}

\subsection{Choosing the shared photon label}

Equation~\eqref{eq:D8} singles out the vacuum of $F$ as the only
photon sector with a negative coefficient in the first line. The aim
is to increase $\|v\|^2$ while keeping the mean contribution of
$N_F-1$ non-negative. Bob can do this by assigning the vacuum and one
non-zero photon number the same label in $T$ and distinguishing them
coherently in $Q$.

Alice prepares $\sum_{a\geq0}\sqrt{p_a}\ket{a,a}_{AS}$, where
$p_a\leq p_0$. Choose $u=\ket{0,0,1}_{QE'F}$, $t=p_0\tau_1/d$ and
$0<\beta<1$. Let $x=r\eta$ and choose an integer $m\geq0$ with
$(m+1)x\geq1-x$, which is possible for every $n>0$. Bob uses the
number-basis isometry
\begin{equation}\label{eq:E1}
  \ket{0}_B\longmapsto\ket{m+1}_T\ket{1}_Q,
  \qquad \ket{b}_B\longmapsto\ket{b}_T\ket{0}_Q\quad(b\geq1).
\end{equation}
The orthogonal flag states ensure that the map is isometric even
though the two $T$ labels coincide. Bob keeps the flag unmeasured.
For the contraction with $\bra u$, the bath contributes one photon and
$E'$ receives none. In Eq.~\eqref{eq:D1} all $a+1$ creation operators
then contribute to $B$, with amplitude $\sqrt{d(a+1)}\,\eta^{a/2}$.
Consequently Alice's local vector in Eq.~\eqref{eq:D7} is
\begin{equation}\label{eq:E2}
  \ket{\chi}=\sqrt{\tau_1 d}\sum_{a\geq0}\sqrt{p_a(a+1)}\,
    \eta^{a/2}\ket{a}_A\ket{a+1}_T,
\end{equation}
and
\begin{equation}\label{eq:E3}
  \alpha:=\braket{u|\sigma|u}/t
    =d^2\sum_{a\geq0}(a+1)\eta^a p_a/p_0\leq1.
\end{equation}
The inequality follows from $\sum_{a\geq0}(a+1)\eta^a=d^{-2}$.
The one-photon bath amplitude specifies the test. A click can still
contain contributions from many bath occupations, as we now show.

\subsection{The two components of the click vector}

Write $v=\ket{0}v_0+\ket{1}v_1$. The first component is
$v_0=\rho\ket{0,1}/t$, since the vacuum branch at Bob cannot occur
when $E'$ is empty and $F$ contains one photon. Contraction with
$\bra{\chi}$ fixes the same signal number $a$ and the same label $a+1$
in $T$ on both sides. For flag zero, Bob received $a+1$ photons.
Number conservation then leaves $q-1$ photons in $E'$ if $q$ entered
from the bath. Thus $v_0$ is supported on $\ket{q-1,q}_{E'F}$ with
$q\geq1$, and
\[
  \ell\braket{v_0|(N_F-1)|v_0}\geq0,
  \qquad \alpha^2\leq\|v_0\|^2\leq\alpha.
\]
For the lower bound keep just the component
$\braket{0,1|v_0}=\alpha$. For the upper bound compress $\rho/t$ to
this subspace, which contains $\ket{0,1}$. By Eq.~\eqref{eq:D2}
the compression lies between zero and the identity, so its square
is bounded by itself.

For flag one, Bob received the vacuum and $T$ has label $m+1$.
Only $a=m$ matches this label in Eq.~\eqref{eq:E2}. All $m+q$ photons
then leave through $E'$. The beam-splitter amplitude from
Eq.~\eqref{eq:D1} is
$(-\sqrt d)^m\eta^{q/2}\sqrt{\binom{m+q}{q}}$. Multiplying by the
conjugate amplitude in Eq.~\eqref{eq:E2} and including the weights gives
\[
 \braket{m+q,q|v_1}
 =\frac{p_m}{t}\sqrt{\tau_1\tau_q\,d(m+1)}\,
       \eta^{(m+q)/2}(-\sqrt d)^m\sqrt{\binom{m+q}{q}} .
\]
Using $\tau_q/\tau_1=r^{q-1}$ yields
\begin{equation}\label{eq:E4}
  |\braket{m+q,q|v_1}|^2
    =\left(\frac{p_m}{p_0}\right)^2
      \frac{(m+1)d^{m+3}\eta^m}{r}\binom{m+q}{q}x^q,
  \qquad q\geq0,
\end{equation}
and these are all its components. Define
\begin{equation}\label{eq:E5}
  H_m=\frac{(m+1)d^{m+3}\eta^m}{r(1-x)^{m+1}}>0.
\end{equation}
Summing the
negative-binomial series $B_m(x)=\sum_{q\ge0}\binom{m+q}{q}x^q
=(1-x)^{-m-1}$ gives $\|v_1\|^2=H_m(p_m/p_0)^2$. When $v_1\ne0$, the
mean photon number of $F$ in this component is
$xB_m'(x)/B_m(x)=(m+1)x/(1-x)\geq1$ by our choice of $m$. The
$F$ term of Eq.~\eqref{eq:D8} is non-negative on both components,
including the negative contribution from $q=0$ in the second one.

\subsection{Gain at finite strength}

In Eq.~\eqref{eq:D5} the linear term is
$\beta t\braket{v|W|v}$, while Eq.~\eqref{eq:D6} bounds the magnitude
of the non-positive remainder by $\beta^2t\|v\|^2$. By
Eq.~\eqref{eq:D8} we have $\braket{v|W|v}\geq\|v\|^2-\alpha$.
Inserting $\|v\|^2=\|v_0\|^2+\|v_1\|^2$ gives
\begin{equation}\label{eq:E6}
  \Delta\geq\beta t
    \left[(1-\beta)\left(\alpha^2+H_m(p_m/p_0)^2\right)-\alpha\right].
\end{equation}
Dephasing $Q$ at the outset would erase the entire off-diagonal
column $v_1$. Its contribution $H_m(p_m/p_0)^2$ is what makes the
bracket positive for sufficiently small fixed $\beta$ when $\alpha$
and $p_m/p_0$ approach one. Since $t$ is proportional to $p_0$, the
remaining task is to compare this gain with the RCI deficit on the
same scale.

\section{A source whose deficit is smaller than its vacuum probability}\label{app:F}

The gain in Eq.~\eqref{eq:E6} carries a factor $t=p_0\tau_1/d$. To beat the
unconstrained benchmark $R_{\mathrm e}$, we seek a source with two properties. Its
probabilities should be nearly constant over the low photon numbers sampled
by the flag, so that the bracket in Eq.~\eqref{eq:E6} becomes positive.
Its RCI deficit $R_{\mathrm e}-R_{\mathrm e}(p)$ should be small compared with $p_0$, so that even
a small positive coefficient of $p_0$ suffices. For $L>0$ take
\begin{equation}\label{eq:F1}
  u_a=\ln\left(1+\frac{L}{a+1}\right),\qquad
  Z_L=\sum_{a\geq 0}u_a^4,\qquad
  p_a=u_a^4/Z_L,\qquad A_L=\ln(1+L).
\end{equation}
The mean photon number is finite for each fixed $L$, because
$p_a=O_L((a+1)^{-4})$. The slow variation of $u_a$ at small $a$ will
enter both estimates.

\subsection{Entropy deficit}

Let $\nu=\eta(2n+1)/d$. We will prove the bound
\begin{equation}\label{eq:F2}
  R_{\mathrm e}(p)\geq R_{\mathrm e}-p_0 B_L,\qquad
  B_L=32(\nu+\nu^2)\left(\frac{1}{3A_L}+\frac{3}{2A_L^2}\right).
\end{equation}
We first reduce the problem to an entropy estimate for a classical
transition matrix. Up to a phase, the channel to the unused output $E'$
is thermal loss with transmissivity $d$. Let $P_{ba}$ be the probability
of finding $b$ photons there given an input number state $\ket a$, and set
$q=Pp$. Since the signal is diagonal in number, so is the state of $E'$.
The purifier $F$ keeps its original thermal marginal. Writing
$H_{\mathrm{Sh}}$ for Shannon entropy in nats, subadditivity gives
\[
 S(E'F)\leq H_{\mathrm{Sh}}(q)+g_{\mathrm e}(n),\qquad
 R_{\mathrm e}-R_{\mathrm e}(p)\leq H_{\mathrm{Sh}}(q)-H_{\mathrm{Sh}}(p)-\ln d.
\]
The thermal entropy has cancelled, leaving only the change in the
number entropy and the factor $d$ from attenuation.

The columns of $P$ sum to one. We need the row sums and a second
moment of the symmetric matrix $K=dP^{\mathsf T}P$. Both follow
from the photon-number generating function. For one mode with
transmissivity $d$, the loss and amplification stages of
Appendix~\ref{app:C} give
\[
 \sum_{b\geq0}P_{ba}s^b
 =\frac{[\eta(1+n)+(d-\eta n)s]^a}{[1+\eta n(1-s)]^{a+1}} .
\]
Multiply by $z^a$ and sum over $a$. For $0\leq s,z<1$, putting
$c(z)=dz+\eta n(1-z)$ gives
\[
 \sum_{a,b\geq0}P_{ba}s^bz^a=\frac{1}{1-z+(1-s)c(z)},\qquad
 G_b(z):=\sum_a P_{ba}z^a
 =\frac{c(z)^b}{[1-z+c(z)]^{b+1}} .
\]
Hence $G_b(1)=1/d$ by continuity from below, and both $dP^{\mathsf T}$
and $K$ are stochastic. A second geometric sum gives
\[
 \sum_{j,a\geq0} K_{ja}z^jt^a
 =d\sum_{b\geq0}G_b(z)G_b(t)
 =\frac{1}{1-zt+\nu(1-z)(1-t)} .
\]
The coefficient of $t^a$ is
$[z+\nu(1-z)]^a/[1+\nu(1-z)]^{a+1}$. Applying
$(z\partial_z-a)^2$ and taking $z\uparrow1$ yields
\begin{equation}\label{eq:F3}
 \sum_j K_{ja}(j-a)^2=(2a+1)\nu+2\nu^2 .
\end{equation}

For fixed $b$, the weights $dP_{bj}$ sum to one. Applying concavity of
$\ln$ to $dq_b=\sum_j dP_{bj}p_j$ and interchanging $a,j$ in half the
resulting sum gives
\begin{equation}\label{eq:F4}
\begin{aligned}
 H_{\mathrm{Sh}}(q)-H_{\mathrm{Sh}}(p)-\ln d
   &=\sum_{a,b}p_aP_{ba}\ln\frac{p_a}{dq_b}\\
   &\leq\sum_{a,j}K_{ja}p_a(\ln p_a-\ln p_j)\\
   &=\frac12\sum_{a,j}K_{ja}(p_a-p_j)(\ln p_a-\ln p_j).
\end{aligned}
\end{equation}
All these entropies are finite. The term with $-\ln p_j$ is integrable
because it grows at most logarithmically for fixed $L$ and $Kp$ has
finite mean. Equation~\eqref{eq:F4} explains why a slowly varying law
helps. Each summand is non-negative and contains two differences of
quantities evaluated at the photon numbers connected by $K$.

For $j\geq a$ write $y=(j+1)/(a+1)$. The ratio
$(1+L/(a+1))/(1+L/(j+1))$ is at most $y$, so $u_a-u_j\leq\ln y$.
Concavity of $\ln(1+x)$ also gives $u_a/u_j\leq y$. Using the derivative
bounds for $u^4$ and $\ln u$ on $[u_j,u_a]$, we obtain
\[
\begin{aligned}
  (u_a^4-u_j^4)(\ln u_a^4-\ln u_j^4)
     &\leq 16u_a^3(u_a-u_j)^2/u_j\\
     &\leq 16u_a^2 y(\ln y)^2\leq16u_a^2\frac{(j-a)^2}{(a+1)^2}.
\end{aligned}
\]
The last step follows from $2\sinh(\varpi/2)\geq\varpi$ for
$\varpi=\ln y$. By symmetry we can sum over $j\geq a$ in
Eq.~\eqref{eq:F4} and remove the factor $1/2$. Restoring the
normalization $Z_L$ and using Eq.~\eqref{eq:F3} bounds the result by
\[
  \frac{16}{Z_L}\sum_{a\geq0}\frac{u_a^2}{(a+1)^2}
    [(2a+1)\nu+2\nu^2]
  \leq\frac{32(\nu+\nu^2)}{Z_L}\sum_{a\geq0}\frac{u_a^2}{a+1}.
\]
The last summand decreases with $a$. Bounding the sum by its first
term and an integral, with $\varpi=\ln(1+L/x)$, gives
\[
  \sum_{a\geq0}\frac{u_a^2}{a+1}
  \leq A_L^2+\int_0^{A_L}\frac{\varpi^2}{1-e^{-\varpi}}\,\mathrm{d}\varpi
  \leq\frac{A_L^3}{3}+\frac32 A_L^2,
\]
where $1/(1-e^{-\varpi})\leq1+1/\varpi$. Since $p_0=A_L^4/Z_L$,
the cubic term leaves one inverse power of $A_L$ in the ratio of the
deficit to $p_0$, as claimed in Eq.~\eqref{eq:F2}.

\subsection{The deficit of a thermal input for the vacuum-flag test}

For a TMSV the vacuum probability is $p_0=(1+N)^{-1}$. Both the
guaranteed gain at large $N$ and the RCI deficit scale as $p_0$.
We compare their coefficients by bounding the actual signed gain
from above and the deficit from below at every finite $N$.

For $0<n<\eta/d$ take the strength $\beta=H_m/[2(1+H_m)]$ of the test
in Appendix~\ref{app:E}, where
$H_m$ denotes the flag coefficient in Eq.~\eqref{eq:E5}. The qubit bound following
Eq.~\eqref{eq:D4} and $\|v\|^2\leq1+H_m$ give
\[
 \Delta\leq\beta t\|v\|^2\ln2\leq p_0\tau_1 H_m\ln2/(2d).
\]
For the deficit $\mathcal D_N=R_{\mathrm e}-R_{\mathrm e}(p)=[C-R(N)]\ln2$, put $a=N-\vartheta$ and
$b=y-\vartheta$. Equation~\eqref{eq:1} gives $a(1+b)=dN(1+n)$ and
$b-a=w-dN$, whence
\[
  (a+u)(b+1-u)=d(N+u)(n+1-u)+\eta u(1-u).
\]
In $\mathcal D_N=g_{\mathrm e}(a)+g_{\mathrm e}(b)-g_{\mathrm e}(N)
-g_{\mathrm e}(n)-\ln d$, use
$g_{\mathrm e}(s)=1+\int_0^1\ln(s+u)\,\mathrm{d}u$ and reverse the
integration variable for $b$ and $n$. Combining the logarithms gives
\begin{equation}\label{eq:F5}
  \mathcal D_N=\int_0^1\ln\left(1+\frac{\eta u(1-u)}{d(N+u)(n+1-u)}\right)\mathrm{d}u
   \ \geq\ \frac{p_0\eta(1-r)}{6(d+\eta/4)}.
\end{equation}
Here we used $\ln(1+s)\geq s/(1+s)$,
$d(N+u)(n+1-u)+\eta u(1-u)\leq(N+1)(n+1)(d+\eta/4)$ and
$\int_0^1u(1-u)\,\mathrm du=1/6$. Equation~\eqref{eq:F5} also
holds at $n=0$ by continuity. For $n>0$, using $\tau_1=r(1-r)$ gives
\[
  \frac{\Delta}{\mathcal D_N}\leq3\ln2\left(d+\frac{\eta}{4}\right)\frac{rH_m}{\eta d},
  \qquad
  \frac{rH_m}{\eta d}\leq\frac{d}{\eta(1+\eta)}(m+1)\left(\frac{\eta}{1+\eta}\right)^m,
\]
where the second bound follows from Eq.~\eqref{eq:E5} and $r<\eta$,
which implies $1-r\eta>d(1+\eta)$. Its right-hand side decreases in
$m$, since the ratio of consecutive terms is at most $2\eta/(1+\eta)<1$.

If $\eta<1/2$, admissibility, $(m+2)r\eta\geq1$, forces $m\geq3$,
and $rH_m/(\eta d)\leq4d\eta^2/(1+\eta)^4\leq1/4$.
If $m=0$ is admissible then $\eta>1/\sqrt2$, and
$rH_m/(\eta d)\leq d/[\eta(1+\eta)]<1/4$. In the remaining case
$\eta\geq1/2$ and $m\geq1$, so $rH_m/(\eta d)\leq2d/(1+\eta)^2\leq4/9$
and $d+\eta/4\leq5/8$. In every case $\Delta/\mathcal D_N\leq\frac56\ln2<1$.
This comparison concerns only this flag, its specified strength and the
signed yield. It motivates the choice of Eq.~\eqref{eq:F1}.

\section{Finite registers and the strict inequality}\label{app:G}

We now prove Theorem~\ref{thm:2} when $n>0$ and $R_{\mathrm e}>0$. Three choices are
made, and in this order: first a finite $L$ that leaves a strict margin
above $R_{\mathrm e}$, then finite photon cutoffs that preserve the margin, and only
then the coding block length. The order matters because the margin itself
tends to zero as the source broadens.

Fix $m$ as in Appendix~\ref{app:E} and put $\beta=H_m/[2(1+H_m)]$. For each fixed
$a$, $p_a/p_0=(u_a/A_L)^4\to1$ as $L$ increases. More explicitly,
$u_a\geq A_L-\ln(a+1)$ and $(1-z)_+^j\geq1-jz$ for $z\geq0$ and
$j\geq1$, giving
\begin{equation}\label{eq:G1}
   (p_m/p_0)^2\geq1-\frac{8\ln(m+1)}{A_L},\qquad
   1-\alpha\leq\frac{4\ln[(1+\eta)/d]}{A_L}.
\end{equation}
For the second inequality average $1-p_a/p_0\leq4\ln(a+1)/A_L$
with the normalized weights $d^2(a+1)\eta^a$ in Eq.~\eqref{eq:E3}.
Under these weights the mean of $a+1$ is $(1+\eta)/d$, so Jensen's
inequality gives the stated bound. The bracket in Eq.~\eqref{eq:E6}
tends to $(1-\beta)(1+H_m)-1=H_m/2$, while $B_L$ in Eq.~\eqref{eq:F2}
tends to zero. Choose $L$ so large that the bracket exceeds $H_m/4$ and
$B_L<\beta\tau_1 H_m/(8d)$. Combining the two bounds gives
\[
 R_{\mathrm e}(p)+\Delta-R_{\mathrm e}
 \geq p_0\left(\frac{\beta\tau_1 H_m}{4d}-B_L\right)
 >\frac{p_0\beta\tau_1 H_m}{8d}.
\]
All factors multiplying $p_0$ in the last expression are independent
of $L$.

We also require a positive yield from merging alone. The bound
$Z_L\geq\lfloor L\rfloor(\ln2)^4$ gives $p_0\to0$. By the comparison
following Eq.~\eqref{eq:D2}, the probability that Bob receives the
vacuum is at most $p_0/\eta$. This is the probability for $Q=1$.
Dephasing the flag bounds $S(Q)$ above by the binary entropy of
this event, which tends to zero. Consequently
\[
 -S(T|A)=R_{\mathrm e}(p)-S(Q|E)\geq R_{\mathrm e}(p)-S(Q)>R_{\mathrm e}/2
\]
for sufficiently large $L$. We impose this further condition before
fixing $L$, so that merging requires no positive initial rate of
entanglement.

\subsection{Cutting off the two accessible modes}

Truncate the source to $a\leq J$ and renormalize its law to $p^{(J)}$.
Bob projects onto $b\leq K$ before applying his flag isometry. He reports
the outcome and both parties discard failures. Write $p_{\mathrm{pass}}$
for the probability of passing, and take $J\geq m$, $K\geq J+1$.
On success, $A$ and $B$ have dimensions at most $J+1$ and $K+1$.
The Schmidt decomposition across $AB:E$ therefore restricts $E$ to
a finite support, even though the physical bath has no photon cutoff.

We check separately the test gain and the initial RCI. Bob's two
projector outcomes give positive unnormalized marginals on $E$ that
sum to the original one. The passing marginal is therefore bounded
by that sum, and normalizing it gives Eq.~\eqref{eq:D8} with
$t=p_0^{(J)}\tau_1/(dp_{\mathrm{pass}})$. Every term of
Eq.~\eqref{eq:E2} with $a\leq J$ survives, with the common factor
$p_{\mathrm{pass}}^{-1/2}$ and the new input law, because it has
$b=a+1\leq K$. Both amplitudes in Eq.~\eqref{eq:E4} survive as well,
since they have $b=0$ and $b=m+1$. The support argument for $v_0$
still applies. Writing $\alpha_J$ for Eq.~\eqref{eq:E3} with
$p^{(J)}$, the gain per initial use thus obeys
\[
 p_{\mathrm{pass}}\Delta_{\mathrm{pass}}
 \geq\frac{\beta p_0^{(J)}\tau_1}{d}
 \left[(1-\beta)\left(\alpha_J^2+H_m(p_m/p_0)^2\right)-\alpha_J\right].
\]
The factor $p_{\mathrm{pass}}$ has cancelled its reciprocal in $t$,
and truncation preserves the ratio $p_m/p_0$.

For the RCI, the normalized input truncations converge in trace
norm and have bounded mean energy at fixed $L$. So do their
complementary outputs. Entropy continuity~\cite{Winter2016}
therefore gives $R_{\mathrm e}(p^{(J)})\to R_{\mathrm e}(p)$.

At fixed $J$ put $q=1-p_{\mathrm{pass}}$. Ignoring Bob's outcome
preserves the marginals on $A$ and $E$. The entropy upper bound for
a mixture on $A$ and concavity on $E$ give
\[
 S(A)\leq h_{\mathrm e}(q)+p_{\mathrm{pass}} S(A)_{\mathrm{pass}}
                +q\ln(J+1),\qquad
 S(E)\geq p_{\mathrm{pass}} S(E)_{\mathrm{pass}},
\]
where $h_{\mathrm e}$ is the binary entropy in nats. Subtraction gives
\begin{equation}\label{eq:G2}
 p_{\mathrm{pass}}R_{\mathrm{pass}}\geq
 R_{\mathrm e}(p^{(J)})-h_{\mathrm e}(q)-q\ln(J+1),
 \qquad R_{\mathrm{pass}}=S(A)_{\mathrm{pass}}-S(E)_{\mathrm{pass}} .
\end{equation}
The estimate uses only $\dim A\leq J+1$ and therefore also applies
to the uniform source in Appendices~\ref{app:J} and~\ref{app:K}.

First choose $J$ large enough that the input RCI and $\alpha_J$ are
close to $R_{\mathrm e}(p)$ and $\alpha$. Then increase $K$ at this fixed $J$,
so $q\to0$. The flag probabilities also approach their uncut values
in these successive approximations. The strict margins for the net
yield and for $R_{\mathrm e}(p)-S(Q)$ therefore allow finite $J,K$ with
\[
 p_{\mathrm{pass}}(R_{\mathrm{pass}}+\Delta_{\mathrm{pass}})>R_{\mathrm e},
 \qquad -S(T|A)_{\mathrm{pass}}>0 .
\]

\subsection{The coding limit}

Fix these registers. From independent uses keep a prescribed number of
passes just below its expectation. Conditional on any pattern with
enough passes, the selected systems are independent copies of the
passing state. Abort with a fixed output if there are too few.
Since $S(T|A)_{\mathrm{pass}}<0$, state merging generates entanglement
without any initial supply~\cite{Merging2007}. It preserves the full
reference $QE$ and produces the distilled ebits separately.

In the ideal merged state, Alice applies her test independently to
each copy. Again keep a fixed number of survivors just below the
expected count. The parties use reverse hashing~\cite{DevetakWinter2005}
on them when its signed yield is positive and discard them otherwise.
In nats per use they can approach
\[
 p_{\mathrm{pass}}\left[-S(T|A)_{\mathrm{pass}}+
 [\mathsf h(Y_{\mathrm{pass}})]_+\right]
 \geq p_{\mathrm{pass}}(R_{\mathrm{pass}}+\Delta_{\mathrm{pass}})>R_{\mathrm e} .
\]
Here $Y_{\mathrm{pass}}$ already includes the survival probability
conditional on passing. Both shortage probabilities and the hashing
error vanish. With the abort rules included, all operations after
merging form one trace-preserving channel, so trace-distance
contractivity adds the merging error only once.

The strict margin absorbs the rate allowances. This proves
Theorem~\ref{thm:2} for $R_{\mathrm e}>0$ with fixed finite registers throughout
the coding limit. For $R_{\mathrm e}\leq0$, take any positive energy in the
unseeded protocol of Appendix~\ref{app:C}.

\section{Pure loss and the uncut source}\label{app:H}

At $n=0$ a special property of the full law in Eq.~\eqref{eq:F1}
makes its RCI optimal under arbitrary two-way distillation. We first
identify the property and its implication for the test of Appendix~\ref{app:D},
then give a converse for general protocols.

For $L>0$,
\[
  u_a=\int_0^1 y^a\,\frac{1-y^L}{-\ln y}\,\mathrm{d}y,
\]
as one sees by integrating $y^{a+t}$ first over $0\leq t\leq L$ and
then over $y$. Let $\nu_L$ be the image, under $z=y_1y_2y_3y_4$, of
the product of four copies of the measure in this integral. Then
$u_a^4=\int z^a\,\mathrm d\nu_L(z)$. Summing these non-negative
terms by Tonelli's theorem gives $Z_L=\int(1-z)^{-1}\,\mathrm d\nu_L(z)$.
Consequently
\begin{equation}\label{eq:H1}
  \mathrm{d}\mu_L(z)=\frac{\mathrm{d}\nu_L(z)}{Z_L(1-z)},\qquad
  \int\mathrm{d}\mu_L=1,\qquad
  p_a=\int(1-z)z^a\,\mathrm{d}\mu_L(z).
\end{equation}
Each geometric law in this mixture describes a thermal signal of mean
$z/(1-z)$, obtained by mixing coherent states with a circular Gaussian
of that variance~\cite{coh,glauber}. This mixture represents the
reduced signal. Alice still holds its purification.

With the bath in vacuum, a coherent signal of amplitude $\gamma$ gives
the product $\ket{\sqrt\eta\,\gamma}_B\ket{-\sqrt d\,\gamma}_{E'}$
with $F$ in vacuum. Thus $BE$ is separable, and concavity of
conditional entropy gives $R_{\mathrm e}(p)=S(B|E)\geq0$. On the other hand,
$N_p=\sum_a a p_a$ is finite for every $L$. The optimality of the
thermal input in Appendix~\ref{app:A} and Eq.~\eqref{eq:F5} at $n=0$
give
\[
 R_{\mathrm e}-R_{\mathrm e}(p)\geq [C-R(N_p)]\ln 2
 =\int_0^1 \ln\!\left(1+\frac{\eta u}{d(N_p+u)}\right)\,\mathrm du>0 .
\]
In particular, $0\leq R_{\mathrm e}(p)<R_{\mathrm e}$ for the uncut source.

Tensor powers, Bob's isometry and the partial trace over $T$ preserve this separability
across $Q:E$. Each conditional density operator on $Q$ is bounded
by $I_Q$. Integrating that bound over the product ensemble gives
$\sigma\leq I_Q\otimes\rho$. For finite-dimensional $Q$ and finite
entropies, logarithmic monotonicity gives $W\leq0$ as a compressed
form. Equation~\eqref{eq:D5} then excludes a gain for every discard
effect, including full strength. Concavity of the conditional entropy
extends the same conclusion to grouping outcomes followed by reverse
hashing of the same register. Retaining the whole state gives zero
change.

\subsection{Arbitrary distillation on the same source}

Let $\omega_{AB}$ be the output of the uncut source, with purification
$\ket{\Psi}_{ABE'}$ after omitting the vacuum on $F$. Here $E_D$
is in ebits and the entropies are in nats. We use the
finite-dimensional identity of Cornelio, de Oliveira and
Fanchini~\cite{Cornelio2011} in the form given by
Coles~\cite[Eqs.~(16) and (41)]{Coles2012}. With the parties exchanged
to match our convention, a pure state on $ABE'$ with separable
$BE'$ marginal satisfies $E_D(AB)\ln2=S(A)-S(E')$.

To apply this identity, project $B$ and $E'$ separately onto photon
numbers $0,\ldots,m$ and normalize the resulting vector. Write $s_m$
for the success probability and $\omega_m$ for its $AB$ marginal.
The product projection preserves separability of $BE'$. Moreover,
photon conservation forces $A$ to have at most $2m$ photons, so all
three systems now have finite support. Consequently
\[
 E_D(\omega_m)\ln2=S(A)_m-S(E')_m .
\]
As $m\to\infty$, $s_m\to1$ and the projected vectors converge in norm.
Each mean photon number is at most $N_p/s_m$, so the two entropies
converge~\cite{Winter2016}. Lower semicontinuity of distillable
entanglement~\cite[Eq.~(B22)]{PirandolaEtAl2026} gives the converse
\[
 E_D(\omega_{AB})\leq\liminf_{m\to\infty}E_D(\omega_m)=R_{\mathrm e}(p)/\ln2 .
\]
The projection on $E'$ is used only to construct approximating states
for this inequality.

For achievability Alice projects her reference onto $a\leq J$.
This commutes with transmission on the other arm, so success prepares
the output of the normalized truncated source $p^{(J)}$. Under pure
loss Bob then has at most $J$ photons. Reverse hashing gives at least
$[R_{\mathrm e}(p^{(J)})]_+/\ln2$ ebits per success. The success probability tends
to one and $R_{\mathrm e}(p^{(J)})\to R_{\mathrm e}(p)$ by the same energy bound. This proves
Theorem~\ref{thm:3} without assuming separability for the complement
of a sharply truncated input.

\section{Two adjacent photon shifts}\label{app:I}

The proof of Theorem~\ref{thm:4} requires a gain that can be estimated uniformly as the bath
occupation tends to zero. The condition on $m$ in Appendix~\ref{app:E} forces the shift to grow as the noise decreases.
Here Bob keeps the same size of register $Q$, a single qubit, but coherently
superposes two adjacent shifts. For the ideal input used in the
single-site calculation, Alice's test cancels the vacuum bath amplitude
and retains two amplitudes from a one-photon bath. Appendix~\ref{app:J}
bounds the residual vacuum component uniformly over the sites when
the signal has finite dimension.

\subsection{Several orthogonal effects}

Use the notation of Appendix~\ref{app:D}. After merging, Alice can test any orthonormal
family $\{\ket{a_i}\}$ in $AT$ with effects $\beta\ket{a_i}\bra{a_i}$, where
$0<\beta<1$. For survival she uses the single Kraus operator
$(I-\beta\sum_i\ket{a_i}\bra{a_i})^{1/2}$. For a common scale $t>0$, set
\[
 v_i=\frac{(\bra{a_i}\otimes I_{QE})\ket{\Psi}}{\sqrt t},\qquad
 h_i=\|v_i\|^2,\qquad Z=t\sum_i\ket{v_i}\bra{v_i},\qquad X=\beta Z.
\]
The probability of click $i$ is $\beta t h_i$. Orthogonality implies
$Z\leq\sigma$. To see the corresponding inverse bound, write the Schmidt
decomposition across $AT:QE$ as
$\ket{\Psi}=\sum_j\sqrt{\lambda_j}\ket{u_j}\ket{w_j}$, summing over
$\lambda_j>0$. With $\sigma^+$ the inverse on the support, we have
\[
 t\langle v_i|\sigma^+|v_i\rangle=\sum_j|\langle a_i|u_j\rangle|^2\leq1.
\]
This equality defines a quadratic form on the domain of $\sigma^{-1/2}$.

Suppose $\rho\leq tI_{E'}\otimes r^{N_F-1}$, as will hold for the uniform
signal below. Let $\Pi_{F=j}$ denote the projector onto $j$ photons in the
bath purifier and set $\ell=\ln(1/r)$. The bound
$\rho/t\leq I+(r^{-1}-1)\Pi_{F=0}$ follows by replacing every eigenvalue
$r^{j-1}$ for $j\geq1$ by one. The logarithm of the right side is
$\ell\Pi_{F=0}$. By operator monotonicity and $\ln x\geq1-1/x$ on the
support, with the regularization of Eq.~\eqref{eq:D8}, we obtain
\[
 \langle v_i|W|v_i\rangle
 \geq h_i-1-\ell\|\Pi_{F=0}v_i\|^2 .
\]
Using $\Tr Z=t\sum_i h_i$ in Eqs.~\eqref{eq:D5} and~\eqref{eq:D6} gives
\begin{equation}\label{eq:I1}
 \Delta\ \geq\ t\sum_i\bigl[\beta(h_i-1-\ell\|\Pi_{F=0}v_i\|^2)-f(\beta)h_i\bigr]
   +D_+(\rho-X_E\|\rho).
\end{equation}
The coefficient $\ell$ diverges as $n\downarrow0$, which explains the need
to suppress the vacuum component. The projectors on $F$ enter only in the
analysis. Alice implements her entire test on $AT$.

\subsection{A single site}

For this calculation use the identity as an input positive form, represented by
the unnormalized vector $\sum_a\ket{a,a}_{AS}$ on finite test coefficients.
The physical input in Appendix~\ref{app:J} is its normalized truncation. For a photon
number $b$ define $x=db$, $c=1/2$ and $\mathcal N(x)=x+c^2(1-x)^2=(1+x)^2/4$.
The scalar $\mathcal N(x)$ normalizes the two entries of Bob's isometry
\[
 k_b=\frac{\sqrt{x}}{\sqrt{\mathcal N(x)}},\qquad
 l_b=\frac{c(1-x)}{\sqrt{\mathcal N(x)}},\qquad
 V\ket{b}=k_b\ket{b,0}_{TQ}+l_b\ket{b+1,1}_{TQ}.
\]
Indeed, $k_b^2+l_b^2=1$, and distinct input numbers give orthogonal
outputs. Fix $C_*>1$ and $M=\lceil C_*\ln(1/d)/d\rceil$. Alice will
use only the pairs $\ket{b,b+1}_{AT}$ for $0\leq b\leq M$. A given
transferred number $b+1$ can come from either $b+1$ photons at Bob
with $Q=0$ or $b$ photons with $Q=1$. For a bath number $q$, photon
conservation then puts $q-1$ or $q$ photons in $E'$, respectively.

Take $t_*=\tau_1/d$ as the scale $t$ for this calculation. At $q=1$
the beam-splitter amplitudes before $V$ are
\[
 \eta^{b/2}\sqrt{(b+1)d},\qquad
 \eta^{b/2}\left(\sqrt{\eta}-bd/\sqrt{\eta}\right).
\]
In the second amplitude the bath photon can leave through $E'$, or it
can reach Bob while one of the $b$ signal photons leaves through $E'$.
Their relative sign follows from Eq.~\eqref{eq:D1}. In $QE'F$ order the
two resulting basis vectors are $\ket{0,0,1}$ and $\ket{1,1,1}$. We
select the normalized direction
$\ket{u}=(\ket{0,0,1}+c\ket{1,1,1})/\sqrt{1+c^2}$ in this plane.
At $q=0$ the only possibility is $\ket{1,0,0}$.

Dividing the contracted amplitudes by $\sqrt{t_*}$ gives real columns
$s$ along $\ket{u}$ and $z/\sqrt r$ along $\ket{1,0,0}$, where
\[
 s_b=\sqrt{\frac{d\eta^b}{1+c^2}}
    \left[\sqrt{x+d}\,k_{b+1}+c\frac{\eta-x}{\sqrt{\eta}}\,l_b\right],
 \qquad z_b=\sqrt{d\eta^b}\,l_b .
\]
Alice maximizes the overlap with $s$ subject to zero overlap with $z$.
The unit vector solving this problem is
\[
 s_\perp=s-z\frac{\langle z,s\rangle}{\|z\|^2},\qquad
 \ket{a}=\frac{1}{\|s_\perp\|}\sum_{b=0}^M(s_\perp)_b\ket{b,b+1}_{AT}.
\]
In this identity-input calculation the vacuum cancellation is exact for
every $r>0$, and the test vector is independent of $r$.

\subsection{The first-order coefficient in loss}

For the resulting contraction $v$, we have
\[
 h\geq\|\Pi_{F=1}v\|^2\geq|\langle u|v\rangle|^2
   =\|s_\perp\|^2=1+\kappa d+o(d).
\]
We derive the expansion in two steps, first evaluating $\|s\|^2$ on
the full half-line and then bounding the cost of the two projections.

\emph{A two-dimensional determinant.}---Set
$A_b=\sqrt{x+d}$ and $B_b=c(\eta-x)/\sqrt{\eta}$. Under the geometric
law $\Pr(b)=d\eta^b$ for $b\geq0$, we have $\mathbb E x=\eta$ and
$\operatorname{Var}x=\eta$. Hence $\mathbb E(A_b^2+B_b^2)=1+c^2$.
The identity for the squared inner product of two real planar vectors gives
\[
 (A_bk_{b+1}+B_bl_b)^2=(A_b^2+B_b^2)(1+l_b^2-l_{b+1}^2)
                     -(A_bl_b-B_bk_{b+1})^2 .
\]
The term $l_b^2-l_{b+1}^2$ arises because the two entries of the
isometry come from neighbouring numbers. It contributes at first order,
whereas the loss from imperfect alignment is quadratic. Indeed,
\[
 A_bl_b-B_bk_{b+1}
 =c\sqrt{x+d}\left[\frac{1-x}{\sqrt{\mathcal N(x)}}-
       \frac{\eta-x}{\sqrt{\eta \mathcal N(x+d)}}\right].
\]
Since $\sqrt{\mathcal N(x)}=(1+x)/2$, the bracket is uniformly $O(d)$ even at
$x=0$, and the mean square of the determinant is $O(d^2)$.

Write $l(x)=(1-x)/(1+x)$. The difference quotient
$[l(x)^2-l(x+d)^2]/d$ is bounded by $\sup|(l^2)'|$, and
$A_b^2+B_b^2$ tends to $\mathcal N(x)$ at fixed $x$. Geometric sums with weights
$d\eta^b$ converge to integrals against $e^{-x}\,\mathrm dx$, since
$\eta^b\leq e^{-db}$ bounds the tails even with any fixed polynomial
factor. Thus
\begin{align*}
 \lim_{d\downarrow0}\frac{\|s\|^2-1}{d}
 &=\frac{1}{1+c^2}\int_0^\infty e^{-x}\mathcal N(x)[-(l^2)'(x)]\,\mathrm dx\\
 &=\frac45\int_0^\infty e^{-x}\frac{1-x}{1+x}\,\mathrm dx=\kappa>0.
\end{align*}
For an exponential random variable $X$ of unit mean, strict convexity gives
$\mathbb E[1/(1+X)]>1/(1+\mathbb E X)=1/2$. This proves positivity since
$(1-X)/(1+X)=2/(1+X)-1$.

\emph{Orthogonalization and truncation.}---The explicit formulas give
$A_bk_{b+1}+B_bl_b=\sqrt{\mathcal N(x)}+O(d(1+x))$ uniformly for $x\geq0$.
Consequently
\[
 \langle z,s\rangle=\frac{c\,\mathbb E(1-x)}{\sqrt{1+c^2}}+O(d)=O(d),
 \qquad
 \|z\|^2\longrightarrow\int_0^\infty e^{-x}l(x)^2\,\mathrm dx>0.
\]
The projection removes only $|\langle z,s\rangle|^2/\|z\|^2=O(d^2)$
from the squared norm. The tails beyond $M$ in all three sums
$\|s\|^2,\|z\|^2,\langle z,s\rangle$ are bounded by a constant times
$\eta^{M+1}[1+(dM)^2]=O(d^{C_*}(1+\ln^2(1/d)))=o(d)$.
This proves the claimed expansion uniformly in the bath parameter.

We will also need the two individual amplitudes in the $F=1$ sector.
In the limit, the factor $\sqrt{\mathcal N(x)}$ in the test cancels the denominator
of $k_b$ or $l_b$. Before dividing by $\sqrt{1+c^2}$ the integrals are
$\int_0^\infty e^{-x}x\,\mathrm dx=1$ and
$c\int_0^\infty e^{-x}(1-x)^2\,\mathrm dx=c$. Tracing out $Q$ removes
their mutual coherence, so the purity of the unnormalized $F=1$ reduction
tends to $(1+c^4)/(1+c^2)^2=17/25$. This quantity determines how much
of the positive relative entropy in Eq.~\eqref{eq:I1} we can retain.

\section{Simultaneous tests and the joint lower limit}\label{app:J}

Alice now prepares the normalized state $L^{-1/2}\sum_{j=0}^{L-1}\ket{j,j}_{AS}$.
The normalization introduces a factor $1/L$ in the lower bound at
each site. To retain a non-zero bound as $L$ increases, we use a
number of sites proportional to $L$. Their spacing must allow Bob to implement all the local isometries
coherently with a small common normalization penalty. The radius associated with the
first $M+2$ number states is of order $\sqrt{M+2}$ in coherent-state
coordinates. The next estimate quantifies the overlap once the separation
at Bob exceeds twice this radius.

Let $\hat D_B(\zeta)$ denote a displacement on $B$. Define
$P=\sum_{b=0}^{M+1}\ket b\bra b$ and
$P_z=\hat D_B(\sqrt{\eta}z)P \hat D_B(\sqrt{\eta}z)^\dagger$.
On a triangular lattice of nearest-neighbour spacing $a_s$ take the sites
\[
 a_s=(2+\varepsilon)\sqrt{(M+2)/\eta},\qquad
 \Lambda=\{z\text{ on the lattice}: |z|^2\leq\gamma L\},\qquad 0<\gamma<1.
\]
For now fix $C_*>1$, $\varepsilon>0$ and $\gamma$. The factor $\sqrt{\eta}$
converts signal displacements to displacements at Bob. The spacing is
independent of $r$.

\subsection{Frame bound}

We show that $\sum_{z\in\Lambda}P_z\leq(1+\xi)I$ with
$\xi=O_\varepsilon(e^{-c_\varepsilon M})$, uniformly in $L$.
For two sites whose centres at Bob are separated by $u$, the overlap
norm is $\|P \hat D_B(u)P\|$. To bound it, insert the coherent-state resolution
of the identity between unit vectors in the two ranges. On each side of
the perpendicular bisector, one of the coherent amplitudes is evaluated
at least $|u|/2$ from its centre. Cauchy--Schwarz bounds the integral on
that half-plane by the square root of the corresponding tail probability.
For the range of $P$ the integrated radial tail operator is diagonal, with
entry at level $j$ given by
\[
 \int_{|\alpha|\geq |u|/2}|\langle j|\alpha\rangle|^2
       \frac{\mathrm d^2\alpha}{\pi}
 =\int_{|u|^2/4}^{\infty}\frac{e^{-y}y^j}{j!}\,\mathrm dy.
\]
The largest entry is at $j=M+1$. Adding the two half-plane bounds gives
\[
 \|P \hat D_B(u)P\|\leq
 2\sqrt{\Pr\{\operatorname{Gamma}(M+2,1)\geq |u|^2/4\}} .
\]

At ratio $v=|u|^2/[4(M+2)]>1$, the gamma tail is at most
$\exp[-(M+2)(v-1-\ln v)]$ by Chernoff's inequality.
For an integer lattice difference $(u_1,u_2)$ the ratio is
$(2+\varepsilon)^2(u_1^2+u_2^2+u_1u_2)/4$.
The quadratic form is at least one away from the origin and at least
$3j^2/4$ for $j=\max(|u_1|,|u_2|)$. There are $8j$ such pairs.
For $j=1$ the ratio is bounded away from one, and for $j\geq2$
the exponent in the overlap bound grows at least as a positive constant
times $(M+2)j^2$. Summing over $j$ gives the stated bound $\xi$
on each off-diagonal block row sum of overlap norms.

More explicitly, the synthesis map $U:\bigoplus_z\operatorname{ran}P_z
\to\mathcal H_B$ sends $(w_z)_z$ to $\sum_z w_z$. The diagonal blocks
of $U^\dagger U$ are identities and the other blocks have the overlap norms
just estimated. The block row bound gives
$\|U^\dagger U\|\leq1+\xi$, using
$2\|w_z\|\|w_{z'}\|\leq\|w_z\|^2+\|w_{z'}\|^2$ for each cross term.
Since $UU^\dagger=\sum_zP_z$, the desired operator inequality follows.

\subsection{Isometry and test}

Take orthogonal summands $T_z$ of $T$. Bob's map from $B$ into
$T_zQ$ has component
\[
 K_z=\frac{VP \hat D_B(\sqrt{\eta}z)^\dagger}{\sqrt{1+\xi}} .
\]
Since $\sum_z K_z^\dagger K_z=\sum_zP_z/(1+\xi)\leq I$, Bob can
complete the map by placing $(I-\sum_zP_z/(1+\xi))^{1/2}$ in a
separate summand $T_{\mathrm{rest}}$ with $Q=0$. This defines one
isometry. Bob merges all of $T$, preserving the superposition of labels.

In summand $T_z$, Alice starts from
$(\overline{\hat D_A(z)}\otimes I_{T_z})\ket a$, with complex conjugation
in the number basis. She projects its $A$ component onto the first
$L$ levels and normalizes to obtain $\ket{a_z}$. The orthogonal
$T_z$ labels guarantee that the $\ket{a_z}$ are orthonormal even
if the projections on $A$ overlap. All clicks give the same instruction
to discard, and the single complementary Kraus operator preserves
coherence on survival.

To see how the site calculation carries over, first omit the finite
projection and use the identity signal. The bra associated with
$\overline{\hat D_A(z)}\ket b$ prepares $\hat D_S(z)\ket b$ on the signal,
by contraction with $\sum_j\ket{j,j}_{AS}$. Equation~\eqref{eq:D1}
carries the displacement to
$\hat D_B(\sqrt{\eta}z)\hat D_{E'}(-\sqrt d\,z)$. The first factor cancels
before $P$ acts, and $P$ retains both levels $b,b+1$ needed by the
test. The scaled contraction at site $z$ is therefore exactly
\[
 v_z^{(\infty)}=(1+\xi)^{-1/2}\hat D_{E'}(-\sqrt d\,z)v .
\]
The displacement acts on $E'$ alone, so the cancellation in $F=0$
survives at every site.

\subsection{Finite signals}

For a displaced number state $\hat D(z)\ket b$ the photon number has
mean $b+|z|^2$ and variance $(2b+1)|z|^2$. For $b\leq M$ and
$|z|^2\leq\gamma L$, Chebyshev's inequality bounds the probability
above the signal cutoff by
\[
 \frac{(2M+1)\gamma L}{[(1-\gamma)L-M]^2}=O_{M,\gamma}(1/L)
\]
for sufficiently large $L$. The transferred number labels in $\ket a$
are orthogonal, so the discarded squared norm is a weighted average
of these tail probabilities. Projecting and normalizing the test
changes it by $O_{M,\gamma}(L^{-1/2})$ in norm.

For the identity input, let $\mathcal M$ map conjugated $AT$ test coefficients
to $QE$ by contraction. It suffices to start with a vector $u$ of
finite support and keep the corresponding finite set of input
levels. Cauchy--Schwarz and Eq.~\eqref{eq:D2} give
\[
 \Tr_Q\ket{\mathcal M u}\bra{\mathcal M u}\leq\|u\|^2 I_{E'}\otimes\tau_F/d .
\]
Indeed, contraction with $u$ is bounded by $\|u\|^2$ times the full
partial trace over $AT$. The left side has rank at most two because
$Q$ is a qubit. Its compression to $F\geq j$ has the same rank bound
and norm at most $\|u\|^2\tau_j/d$. Taking the trace yields
\[
 \|\Pi_{F\geq j}\mathcal M u\|^2\leq 2\tau_j\|u\|^2/d\qquad(j\geq0).
\]
In particular, $\mathcal M$ extends by continuity to square-summable test
coefficients and $\|\mathcal M/\sqrt{t_*}\|\leq\sqrt{2/r}$.

For the normalized input the scale is $t=t_*/L=\tau_1/(dL)$.
The signal factor $L^{-1/2}$ cancels that in $\sqrt t$, so the
scaled column $v_z$ is $\mathcal M/\sqrt{t_*}$ applied to the conjugated,
projected and normalized test. Hence
\[
 \sup_{z\in\Lambda}\|v_z-v_z^{(\infty)}\|
 =O_{M,\gamma}\bigl((rL)^{-1/2}\bigr),\qquad
 \sup_{z\in\Lambda}\ell\|\Pi_{F=0}v_z\|^2
 =O_{M,\gamma}\!\left(\frac{\ln(1/r)}{rL}\right),
\]
where the second estimate uses $\Pi_{F=0}v_z^{(\infty)}=0$.

The residual vanishes as $L\to\infty$ at fixed $d,n>0$.
The estimate need not be small if $r$ decreases with $L$.

\subsection{The net yield}

The uniform signal satisfies $\theta\leq I/L$, so Eq.~\eqref{eq:D2}
gives the hypothesis on $\rho$ in Appendix~\ref{app:I} with $t=\tau_1/(dL)$.
Uniformly over the sites, $\|\Pi_{F=0}v_z\|^2=o_L(1)$ and
$\|v_z\|^2\geq g_d-o_L(1)$, where
\[
 g_d=\frac{\|s_\perp\|^2}{1+\xi}=1+\kappa d+o(d).
\]
The $o(d)$ is independent of $n$ because the frame penalty is
exponentially small in $M$ and the local estimate uses only $F=1$.

\emph{Recovering part of the quadratic cost.}---Set
$\Pi_1=\Pi_{F=1}$ and $X_1=\Pi_1X_E\Pi_1$. Apply data processing
to $D_+(\rho-X_E\|\rho)$ by measuring the non-zero eigenvectors
of $X_1$ and including one outcome for the complement. This measurement
serves only to bound the divergence. Neither party needs access to the
environment. The complementary outcome contributes a non-negative
divergence and can be dropped. For an eigenvector
with removed mass $x$ and original mass $p$ we have $x\leq p\leq t$
because $X_E\leq\rho$ and $\Pi_1\rho\Pi_1\leq t\Pi_1$. The scalar
divergence is $pf(x/p)\geq x^2/(2p)\geq x^2/(2t)$ by
Eq.~\eqref{eq:D6}. Hence
\[
 D_+(\rho-X_E\|\rho)\geq\frac{\Tr X_1^2}{2t}
 \geq\frac{\beta^2t}{2}\sum_{z\in\Lambda}\Tr Y_z^2,\qquad
 Y_z=\Tr_Q\ket{\Pi_1v_z}\bra{\Pi_1v_z}.
\]
Indeed $X_1=\beta t\sum_zY_z$, and all cross terms
$\Tr Y_zY_{z'}$ are non-negative. This argument requires no
orthogonality of the displaced states in the environment.

After $L\to\infty$ the mean of the purities $\Tr Y_z^2$ is
$17/25+o_d(1)$. The displacements leave each purity unchanged,
and the factor $(1+\xi)^{-2}$ tends to one. Since the coefficient
of $h_i$ in Eq.~\eqref{eq:I1} is $\beta-f(\beta)>0$, replacing
$h_i$ by its lower bound preserves the inequality. The positive term
$\beta(g_d-1)$ has order $\beta d$ while the relative entropies
contribute at order $\beta^2$. To balance them, take $\beta=bd$,
where $b$ now denotes a positive constant. Using $f(\beta)=\beta^2/2+O(\beta^3)$ gives
\begin{align*}
 \liminf_{L\to\infty}\frac{\Delta}{t|\Lambda|}
 &\geq\beta(g_d-1)-f(\beta)g_d+\tfrac12\beta^2[17/25+o_d(1)]\\
 &=d^2[b\kappa-4b^2/25+o_d(1)] .
\end{align*}
The quadratic is maximized at $b=25\kappa/8$, giving
$d^2[25\kappa^2/16+o_d(1)]$. This choice has $\beta<1$ for all
sufficiently small $d$.

\emph{The initial reverse coherent information.}---We next show
that the signal's RCI tends to $R_{\mathrm e}$. For fixed input number $j$,
the number at $E'$ has mean $dj+\eta n$ and variance
$d\eta[(2n+1)j+n]+\eta^2 n(n+1)$. Indeed, the number operator is
$dN_S+\eta N_e-\sqrt{d\eta}(s^\dagger e+e^\dagger s)$.
The cross terms with the last parenthesis vanish in expectation
for a diagonal bath and fixed $j$, and its square has expectation
$(2n+1)j+n$.

A single entropy estimate will also serve for the finite example in
Appendix~\ref{app:K}. Write $m=d(L-1)+\eta n$ for the largest
conditional mean and $V_L$ for the largest conditional variance
over $0\leq j<L$. If $B'$ is the photon number at $E'$, then
\[
 \mathbb E[(B'-m)_+^2]\leq V_L .
\]
Indeed, at each $j$ the squared excess is bounded by the squared
deviation from the conditional mean. Compare the output with the
diagonal state whose probabilities are proportional to
$\exp[-(b-m)_+^2/L^{4/3}]$. Non-negativity of relative entropy
gives
\[
 S(E')\leq \ln Z+\frac{V_L}{L^{4/3}},\qquad
 Z=\sum_{b\geq0} e^{-(b-m)_+^2/L^{4/3}}
 \leq 1+m+\frac{\sqrt\pi}{2}L^{2/3}.
\]
The last inequality bounds the decreasing sum by its first term
plus the integral over the positive half-line. Since
$m=dL+O(1)$ and $V_L=O(L)$, we have
$S(E')\leq\ln(dL)+O_{d,n}(L^{-1/3})$.
Now $S(A)=\ln L$ and $S(E)\leq S(E')+g_{\mathrm e}(n)$ give
$S(A)-S(E)\geq R_{\mathrm e}-O_{d,n}(L^{-1/3})$. Equation~\eqref{eq:D3}
supplies the upper bound $R_{\mathrm e}$.

\emph{From a single site to a rate per use.}---A fundamental cell
of the triangular lattice has area $\sqrt3\,a_s^2/2$. The disc
has area $\pi\gamma L$, and at fixed spacing its boundary cells
occupy area $O(\sqrt L)$. It follows that
\[
 \lim_{L\to\infty}t|\Lambda|
   =\frac{\tau_1}{d}\frac{2\pi\gamma}{\sqrt3\,a_s^2}.
\]
This factor converts the per-site estimate into a gain in nats per
use. More explicitly, let $P_d$ be the single-site purity of the
unnormalized $F=1$ reduction in Appendix~\ref{app:I}, divided by
$(1+\xi)^2$. At fixed $d,n>0$ with $R_{\mathrm e}>\ln 2$, the limiting RCI
and the gain estimate give
\[
 (Q_2-C)\ln 2\geq
 \frac{\tau_1}{d}\frac{2\pi\gamma}{\sqrt3\,a_s^2}
 \left[\beta(g_d-1)-f(\beta)g_d+\frac{\beta^2}{2}P_d\right].
\]
Here $P_d\to17/25$ and $g_d=1+\kappa d+o(d)$ independently
of $n$. With $\beta=25\kappa d/8$, the bracket is strictly positive
for sufficiently small $d$. Substituting $a_s$, using $\tau_1/n=(1+n)^{-2}$
and $d(M+2)/\ln(1/d)\to C_*$, and converting to bits, we obtain
\begin{equation}\label{eq:J1}
 \liminf_{d,n\downarrow 0}\frac{(Q_2-C)\ln(1/d)}{nd^2}
 \geq\frac{25\kappa^2}{16\ln 2}\frac{2\pi\gamma}{\sqrt{3}(2+\varepsilon)^2C_*}
 \ \longrightarrow\ \frac{25\pi\kappa^2}{32\sqrt{3}\ln 2}.
\end{equation}
The arrow takes $C_*\downarrow1$, $\varepsilon\downarrow0$ and
$\gamma\uparrow1$ after the joint lower limit. Once $L$ has been
sent to infinity, the one-photon estimates are independent of $n$,
so the argument allows any relative rates of decrease of $d$ and $n$.

\subsection{Operational order}

To justify the rate calculation, first hold $d,n,M,L$ fixed.
Bob projects onto a sufficiently large finite interval of photon
numbers before his isometry and retains the passes. If the pass
probability is $p_{\mathrm{pass}}$, the conditional environmental
state is bounded above by $\rho/p_{\mathrm{pass}}$, so the scale
in Eq.~\eqref{eq:I1} becomes $t/p_{\mathrm{pass}}$. Multiplying
the conditional rate by $p_{\mathrm{pass}}$ restores the weight per
original use. Each $T_z$ is finite, and in $T_{\mathrm{rest}}$
only the span of the finitely many input images is needed.

At each such cutoff, take the coding limit first. Signed merging
preserves the purifying reference. A fixed output on aborted batches
makes the subsequent operations trace preserving, so contractivity
counts the merging error only once. The merging yield equals
the initial RCI minus $S(Q|E)$ and is at least the initial RCI
minus $\ln2$. Since $R_{\mathrm e}=-\ln d-g_{\mathrm e}(n)$ diverges in this
corner, sufficiently large $L$ and sufficiently high cutoff allow
positive merging yield.

Finally raise Bob's cutoff at fixed $L$. The pass probability tends
to one, the normalized pure vector converges, and the tests involving
$F=0,1$ converge. Equation~\eqref{eq:G2} with $J=L-1$ shows that the weighted
initial RCI loses at most $h_{\mathrm e}(1-p_{\mathrm{pass}})
+(1-p_{\mathrm{pass}})\ln L$, which vanishes at fixed $L$. We can then let $L\to\infty$ separately for
each fixed channel, followed by the joint lower limit of
Eq.~\eqref{eq:J1}. At each finite stage the protocol uses a physical
input and finite local coding registers.

\section{A finite example at small loss and low noise}\label{app:K}

Here the signal dimension is held fixed, and we compare the resulting rate
with the unrestricted RCI $R_{\mathrm e}$. Two estimates are needed: a lower bound on
the gain from the pairs that pass Bob's projection, weighted by the
probability of passing, and a bound on the RCI lost by using a finite
signal and discarding the failures. Rates are in nats per use until the
final conversion.

Choose $\eta=0.99$, $n=10^{-4}$, and $L=10^{120}$.
The source is uniform on $0,\ldots,L-1$, with mean photon number
$(L-1)/2$. Bob projects onto $b\le 2L$ and keeps the pairs that
pass this test, which occurs with probability $p_{\mathrm{pass}}$. The physical bath retains its
full thermal distribution. We use the split of Appendix~\ref{app:I} with
$M=2000$ and the site labels of Appendix~\ref{app:J}. For a square lattice we set
\[
 a_s=110,\qquad |z|^2\le L/2,\qquad
 \xi=10^{-20},\qquad \beta=3\times10^{-3},\qquad
 t=\frac{\tau_1}{dL p_{\mathrm{pass}}}.
\]
Bob retains a single qubit $Q$ shared by all sites. He merges the
site spaces (through level $M+2$) and the span of the remaining
images of his input levels up to $2L$. These registers are finite.
Alice applies the positive square root of the complementary effect
on the survival branch, and the parties hash the surviving pairs.

\subsection{Bounds at one site}

We need a lower bound on the squared norm of the test column and on
the purity of its unnormalized $F=1$ reduction. To compute both,
absorb the factors $\sqrt{d\eta^b}$ of Appendix~\ref{app:I} into the inner
product $\langle u,v\rangle=\sum_{b=0}^{2000}d\eta^b u_b v_b$.
For $x=db$, the three real columns to use are
\[
 u_b=\frac{2(x+d)}{1+x+d},\qquad
 v_b=\frac{(\eta-x)(1-x)}{1+x},\qquad
 z_b=\frac{1-x}{1+x}.
\]
Here $z_b$ is the vacuum column in the weighted coordinates. Project
$u,v$ onto the orthogonal complement of $z$ to obtain $u',v'$. With
$\lambda=1/(2\sqrt{\eta})$, write $\mathsf g=\lVert u'+\lambda v'\rVert^2$.
The factor $1/(1+c^2)=4/5$ in Appendix~\ref{app:I} gives
$\|s_\perp\|^2=4\mathsf g/5$. The two squared $F=1$ amplitudes before the common
lattice normalization are
\[
 \mathsf a=\langle u',u'+\lambda v'\rangle^2/\mathsf g,\qquad
 \mathsf b=\langle v',u'+\lambda v'\rangle^2/(\eta \mathsf g).
\]
Tracing over $Q$ removes the cross term between the two amplitudes.
Their $E'$ number states are orthogonal, so the purity is $\mathsf a^2+\mathsf b^2$.

Only lower bounds on the norm and purity are needed. Let $\mathsf G$ be
the Gram matrix of $u,v,z$ in the weighted inner product. Projection
gives the two-dimensional Gram matrix
\[
 \mathsf H_{ij}=\mathsf G_{ij}-\mathsf G_{iz}\mathsf G_{zj}/\mathsf G_{zz}\qquad (i,j\in\{u,v\}).
\]
Putting $p_u=\mathsf H_{uu}+\lambda \mathsf H_{uv}$ and $p_v=\mathsf H_{uv}+\lambda \mathsf H_{vv}$
gives $\mathsf g=p_u+\lambda p_v$, $\mathsf a=p_u^2/\mathsf g$, and $\mathsf b=p_v^2/(\eta \mathsf g)$.
Substituting the finite sums gives
\begin{equation}\label{eq:K1}
 \frac{4\mathsf g}{5}-1>1.34\times10^{-3},\qquad
 \mathsf a^2+\mathsf b^2>0.683.
\end{equation}
These comparisons can be made exactly. The entries of $\mathsf H$ are rational.
After multiplying the second inequality by $\mathsf g^2$ and using
$\lambda^2=25/99$, each comparison reduces to the sign of
$a+b\lambda$ for rational $a,b$. For terms of opposite signs it
suffices to compare $99a^2$ and $25b^2$.

\subsection{Spacing and finite projections}

For nearest neighbours the gamma ratio of Appendix~\ref{app:J} is
$\eta a_s^2/[4(M+2)]>1.49$. A square lattice shell of maximum
coordinate index $j\ge 1$ contains $8j$ points with ratio at least
$1.49j^2$. Since $1001(1.49-1-\ln 1.49)>91$ and $v-1-\ln v$ at
$v=1.49j^2$ is at least $j^2$ times its value at $1.49$, the
Chernoff bound gives a row sum below
$16\sum_{j\ge 1}j e^{-91j^2}<\xi$.
Every point in the disc of radius $\sqrt{L/2}-110/\sqrt{2}$ belongs
to a lattice cell whose centre is retained. Dividing the area by the
cell area gives the site count
\[
 \frac{k}{L}\ge\frac{\pi(1-110/\sqrt L)^2}{2\cdot 110^2}
 >1.28\cdot 10^{-4}.
\]

The displaced reference levels have variance at most $4001 L/2$
and mean at least $L-L/2-M\ge L/4$ below the cutoff. Chebyshev's
inequality therefore bounds their lost probability by $8(4001)/L$.
Orthogonality of the $T$ labels gives the same bound for the whole
test. If the lost probability is $q$, the squared distance to the
normalized projection is $2(1-\sqrt{1-q})\le 2q$, so the test
vector changes by less than $4\cdot10^{-58}$. In units of $\sqrt t$
the contraction norm is at most $\sqrt{2/r}<142$.

For Bob to receive more than $2L$ photons when at most $L-1$ entered
in the signal, the bath must supply at least $L+2$. Hence photon
conservation gives $1-p_{\mathrm{pass}}\le r^{L+2}$. The unnormalized
rejected vector has norm $\sqrt{1-p_{\mathrm{pass}}}$. The normalization
on passing cancels against the factor $p_{\mathrm{pass}}^{-1/2}$ in
$\sqrt t$, so Bob's projection changes the scaled column by at most
$\sqrt{(1-p_{\mathrm{pass}})dL/\tau_1}$.

\subsection{Finite errors and the achievable rate}

Combining both errors gives a scaled vector error $\epsilon<10^{-54}$.
The ideal displaced column has zero vacuum component. Its squared
norm is at least $(4\mathsf g/5)/(1+\xi)$, and the purity of its $F=1$
reduction is $(\mathsf a^2+\mathsf b^2)/(1+\xi)^2$. The powers of
$1+\xi$ follow from the frame multiplier $(1+\xi)^{-1/2}$ in the
vector. With $\delta_0=1.33\times10^{-3}$, Eq.~\eqref{eq:K1}
therefore gives
\[
 h_i-1>\delta_0,\qquad
 \ell\lVert\Pi_{F=0}v_i\rVert^2<10^{-20},\qquad
 \Tr\bigl[(\Tr_Q\ket{\Pi_1v_i}\bra{\Pi_1v_i})^2\bigr]>0.68 .
\]
Indeed, the vacuum term is bounded by $\ell\epsilon^2$. The reduced
trace-norm error is at most $(2\sqrt{2/r}+\epsilon)\epsilon$, by
expanding the difference of the rank-one operators. For reductions
$U,V$ the purity error is at most
$\|U-V\|_1(\|U\|+\|V\|)$, with each operator norm at most
$(\sqrt{2/r}+\epsilon)^2$.

In Eq.~\eqref{eq:I1} the coefficient of $h_i$ is $\beta-f(\beta)>0$.
Substituting the lower bound $1+\delta_0$ for $h_i$, using
$f(\beta)\le\beta^2/[2(1-\beta)]$, and including the positive
marginal correction of Appendix~\ref{app:J} gives a gain per site in units
of $t$ of at least
\[
 \beta(\delta_0-10^{-20})-\frac{\beta^2(1+\delta_0)}{2(1-\beta)}
 +\frac{\beta^2}{2}(0.68)>2.5\cdot10^{-6}.
\]
Since only passes contribute and $\tau_1/d>9.9\times10^{-3}$, the gain per original use obeys
\[
 p_{\mathrm{pass}}\Delta>
 p_{\mathrm{pass}}kt\,(2.5\cdot10^{-6})
 =\frac{\tau_1}{d}\frac{k}{L}\,(2.5\cdot10^{-6})
 >3.168\times10^{-12}.
\]

\subsection{The full RCI benchmark}

For $I_L=\ln L-S(E)$, use Appendix~\ref{app:J} with $m<dL$,
$V_L<0.011L$ and $\ln(1+x)\leq x$ to get
\[
 R_{\mathrm e}-I_L\leq S(E')-\ln(dL)
 \leq\frac{1+(\sqrt\pi/2)L^{2/3}}{dL}+0.011L^{-1/3}
 <9\times10^{-39}.
\]
With $q=1-p_{\mathrm{pass}}\leq r^{L+2}<10^{-40}$, Eq.~\eqref{eq:G2}
at $J=L-1$ gives
\[
 R_{\mathrm e}-p_{\mathrm{pass}}R_{\mathrm{pass}}\leq
 R_{\mathrm e}-I_L+h_{\mathrm e}(q)+q\ln L
 \leq R_{\mathrm e}-I_L+q\ln(eL/q)<5\times10^{-38}
\]
in nats. Since $R_{\mathrm e}=\ln100-g_{\mathrm e}(10^{-4})>4$ and
$S(Q|E)\leq\ln2$ on passing, the merging yield is positive.

The net gain exceeds $3\times10^{-12}$ nats per use. At fixed input
dimension the parties can therefore achieve
$R_{\mathrm{ach}}-C=3\times10^{-12}/\ln 2\simeq4.33\times10^{-12}$
bits per use as the distillation block length tends to infinity.

\section{An upper bound on the gain of the lattice test}\label{app:L}

Consider the lattice test of Appendix~\ref{app:J} with $\beta=bd$
and fixed $b$ and lattice parameters. The qubit bound following
Eq.~\eqref{eq:D4} limits the increase in signed reverse hashing
yield to $\ln 2$ per discarded copy. At signal dimension $L$ and photon cutoff $K$,
write $p_{L,K}$ for the pass probability and $\Delta_{L,K}$ for
the change in signed yield conditional on passing. With
$t=\tau_1/(dL)$, the conditional scale is $t/p_{L,K}$, and the
discard probability $\Tr X$ gives
\[
 p_{L,K}[\Delta_{L,K}]_+
 \leq p_{L,K}(\ln 2)\Tr X
 =(\ln2)\,\beta t\sum_{z\in\Lambda}\|v_{z,K}\|^2 .
\]
At fixed $L,d,n$ there are finitely many sites and
$v_{z,K}\to v_z$ as $K\to\infty$. The rank-two estimate of
Appendix~\ref{app:J} at $j=1$, divided by $t_*=\tau_1/d$, gives
$\|\Pi_{F\geq1}v_z\|^2\leq2$. The vacuum component has squared
norm $o_L(1)$ uniformly over $z$. Using the limiting site density gives
\[
 \limsup_{L\to\infty}\limsup_{K\to\infty}
 p_{L,K}[\Delta_{L,K}]_+
 \leq 2(\ln 2)\,b\tau_1\,\frac{2\pi\gamma}{\sqrt3\,a_s^2}
 =O\!\left(\frac{nd}{\ln(1/d)}\right).
\]
Here $\tau_1=n/(1+n)^2$ and $a_s^{-2}=O(d/\ln(1/d))$. This
test therefore recovers at most a vanishing fraction of the gap of order
$nd$ as $d,n\downarrow0$. The bound applies only to the signed hashing
gain of this test at the stated strength.

\twocolumngrid

\end{document}